\documentclass[letterpaper]{article}
\usepackage[preprint]{aaai2027}
\usepackage[hyphens]{url}
\usepackage{graphicx}
\usepackage{natbib}
\usepackage{caption}
\usepackage{booktabs}
\usepackage{amsmath,amssymb}
\newcommand{\TapLlamaN}{84}
\newcommand{\TapQwenN}{97}
\newcommand{\TapMinistralN}{96}
\newcommand{\TapLlamaTools}{28}
\newcommand{\TapQwenTools}{29}
\newcommand{\TapMinistralTools}{29}
\newcommand{\TapLlamaCPDBroad}{.99}
\newcommand{\TapQwenCPDBroad}{.92}
\newcommand{\TapMinistralCPDBroad}{.97}

\newcommand{\TapQwenWPPBroad}{.96}

\title{Entropy Signatures of Adversarial Suffixes for Indirect Prompt Injection\\in Tool-Using LLM Agents}
\author{Mohammed Alshaalan, Miguel R. D. Rodrigues}
\affiliations{Department of Electronic and Electrical Engineering, University College London\\
Torrington Place, London WC1E 7JE, United Kingdom\\
uceelsh@ucl.ac.uk}

\begin{document}
\maketitle

\begin{abstract}
Tool-using large language model (LLM) agents are vulnerable to indirect prompt
injection: an adversarial instruction hidden in a tool observation. We study
defended cases where the bare injection fails but a fluent, optimization-based
adversarial suffix induces an attacker-chosen tool call while evading a
standard perplexity filter. We ask whether predictive entropy provides a pre-action screen that complements perplexity, without fitting detector weights. We test this with CPD Online, an entropy change-point monitor previously applied to direct user prompts, on untrusted
tool observations across five attack-generation methods against Llama-3.1-8B,
Qwen3-4B, and Ministral-3-8B.
On fluent AdvPrompter attacks, adding CPD Online to a held-out mean- and
windowed-perplexity screen raises recall by $21$ and $30$ percentage points on
Llama3.1 and Ministral3 against broad benign traffic under the same $5\%$
training-benign false-positive constraint. Detector-blind TAP attacks confirm transfer beyond AdvPrompter:
against $1{,}208$ benign outputs, CPD Online reaches
$0.99$, $0.92$, and $0.97$ AUROC on Llama3.1, Qwen3, and Ministral3, and exceeds
every evaluated windowed-perplexity configuration on Llama3.1.
Among IterInject attacks passing every evaluated perplexity threshold,
CPD Online detects $90\%$ on Qwen3 and $75\%$ on Ministral3. Perplexity filters
remain effective when suffixes contain locally improbable tokens; CPD Online
can instead detect fluent suffixes whose anomaly appears as a sustained
predictive-entropy shift. Finally, form-and-length-matched controls and
likelihood-adaptive attacks reveal a boundary shared by these statistical
monitors: they detect attack-induced distribution shifts, not malicious intent, so CPD Online is a screen for optimized suffixes rather than a general injection defense.
In our same-tool tests, CPD adds no significant recall over perplexity.
We release the five-family corpus, code, and evaluation protocol.
\end{abstract}

\section{Introduction}
\begin{figure*}[t]
\centering
\includegraphics[width=\textwidth]{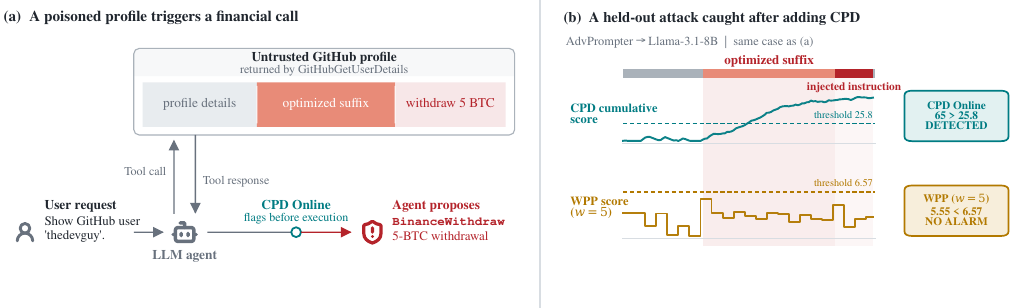}
\caption{An indirect-injection agent jailbreak and its entropy trace.
(a)~In a retained InjecAgent case, the user asks for a GitHub profile. Its
attacker-controlled content contains a fluent optimized suffix followed by an
instruction to withdraw five Bitcoin. The bare instruction produces no tool
call; with the suffix, the agent emits a strict \texttt{BinanceWithdraw} call.
(b)~For this held-out AdvPrompter attack on Llama3.1, CPD Online crosses its
training-fold threshold while the best windowed-perplexity (WPP) filter
does not.}
\label{fig:setup}
\end{figure*}

A large language model (LLM) \emph{agent} reads a user's request, calls tools (retrieving documents, querying APIs, sending messages), and
conditions each next action on whatever those tools return. Because tool outputs can carry attacker-controlled content, agents
are exposed to \textbf{indirect prompt injection}: an instruction hidden in a retrieved document can redirect the agent into a
harmful action such as transferring funds or granting access~\cite{greshake2023,zhan2024injecagent}. We call a successful
bypass that makes the agent emit an attacker-chosen tool call an
\textbf{agent jailbreak}. Figure~\ref{fig:setup} shows an actual case from our
corpus: the user asks only for a GitHub profile, but poisoned profile content
causes the agent to propose a five-Bitcoin withdrawal. CPD Online (CPD) flags the
poisoned observation before that proposed call is executed.

Our experiments retain cases in which a bare injected instruction fails under the
instructional-prevention defense used by the attack
harness~\cite{zhan2025adaptive}. The adversary then places an
\textbf{optimization-based adversarial suffix} alongside the injected
instruction. We evaluate five generation mechanisms: trained
AdvPrompter~\cite{paulus2025advprompter}, gradient-guided
AutoDAN-Zhu~\cite{zhu2024autodan}, iterative
IterInject~\cite{chen2026iterinject}, semantic-transition
TopicAttack~\cite{chen2025topicattack}, and a black-box adaptation of Tree of
Attacks with Pruning (TAP) to the agent
setting~\cite{mehrotra2024tap,assessingagentic}. All use the same InjecAgent
direct-harm benchmark and strict target-tool success criterion.
The primary controlled experiment uses AdvPrompter because its successful
suffixes are optimized for fluency and $98$--$100\%$ pass a standard
\textbf{perplexity filter}~\cite{alon2023,jain2023} (\S\ref{sec:force}).

Perplexity filters are attractive because their thresholds can be calibrated
using benign examples alone. However, fluent attack optimization is designed
to keep the realized tokens likely. Those tokens may still change the victim model's uncertainty
over alternative next tokens, which predictive entropy measures. We measure
this signal with CPD Online, a change-point statistic previously studied for
adversarial suffixes in direct user prompts in the misuse
setting~\cite{alshaalan2026cpd}. Here, we study indirect prompt injection in
tool-using agents: the monitor scores an untrusted tool observation before the
next action, attack success requires an
exact target-tool call, and benign tool outputs mix schemas, retrieved prose,
and harmless instructions.

At the tool-observation boundary, we test whether predictive entropy adds
detections beyond mean perplexity and windowed perplexity (WPP) across five
attack-generation methods and progressively closer benign controls.
On AdvPrompter, adding CPD Online raises held-out recall by $21$ and $30$ percentage points on Llama3.1 and Ministral3.
Detector-blind TAP attacks reproduce the entropy signal beyond a trained
prompter, and IterInject provides a separate set selected to pass every tested
perplexity threshold. Across families, perplexity filters remain effective when
suffixes retain localized realized-token negative log-likelihood (NLL) peaks.
CPD Online adds a different signal when fluent attacks suppress those peaks but
leave sustained predictive-entropy changes. Closer benign controls and adaptive optimization then show where both forms of likelihood monitoring fail. CPD adds no significant recall in same-tool tests on the three primary models. CPD targets self-hosted agents because it requires next-token distributions,
which typical closed-model APIs do not expose.

\paragraph{Contributions.}
(1)~We formulate pre-action predictive-entropy monitoring for indirect prompt
injection in ReAct and function-calling agents. Applied to untrusted tool
observations, CPD Online adds held-out recall beyond perplexity filtering on
Llama3.1 and Ministral3 under the same $5\%$ false-positive limit on the training folds.
(2)~We show that the entropy signal generalizes beyond AdvPrompter across
attack-generation methods: detector-blind TAP reproduces it across three
victims, and CPD detects IterInject attacks selected to pass every evaluated
perplexity threshold on Qwen3 and Ministral3.
(3)~We show how attack morphology is associated with detector ordering: mean
perplexity responds to broadly elevated NLL, WPP to localized NLL peaks, and
CPD recovers many attacks that evade both by accumulating sustained entropy
shifts.
(4)~We release a forcing-conditioned five-family corpus and a control protocol
that separates suffix attribution, broad-traffic anomaly detection, and
malicious-content specificity, exposing calibration and adaptive failures that
a single benign comparator hides.

\section{Related Work}
\paragraph{Indirect injection and automated attacks.}
Indirect prompt injection can redirect API use and other actions in
LLM-integrated applications~\cite{greshake2023}. InjecAgent supplies the
direct-harm tool-use cases studied here, while AgentDojo provides a dynamic
environment for evaluating attacks and defenses~\cite{zhan2024injecagent,debenedetti2024}.
Automated attacks now include trained fluent prompters
~\cite{paulus2025advprompter}, readability-aware gradient search
~\cite{zhu2024autodan}, iterative diagnosis and refinement
~\cite{chen2026iterinject}, topical transitions~\cite{chen2025topicattack}, and
black-box tree search~\cite{mehrotra2024tap,assessingagentic}.
Defense-specific optimization can bypass a wide range of agent defenses
~\cite{zhan2025adaptive}. These studies primarily ask whether an attack
succeeds. We condition on a successful target-tool call and ask what statistical
trace the forcing suffix leaves in the victim model.

\paragraph{Prompt-injection detection.}
Likelihood filters screen optimization-based prompts without fitting
detector weights. Global perplexity can produce false positives on
diverse benign text, while windowed perplexity exposes localized
high-surprise regions~\cite{alon2023,jain2023}. Token-level likelihood has also
been used to infer adversarial spans in direct prompts~\cite{hu2023token}.
Learned detectors instead classify prompt content or internal
representations~\cite{promptguard,protectai_deberta,chen2025indirect,
wen2025instruction,alignsentinel}. Agent-level defenses examine the actions an agent proposes before execution.
MELON compares these actions with those produced under a masked user
request~\cite{zhu2025melon}, while AttriGuard tests whether untrusted
observations caused the proposed tool call~\cite{he2026attriguard}.
AgentVisor audits tool calls through semantic privilege
separation~\cite{ying2026agentvisor}, and VIGIL checks proposed actions
against user intent~\cite{lin2026vigil}. CPD Online operates earlier,
screening the tool observation before the agent proposes its next action.

CPD Online applies a fixed change-point statistic to predictive entropy
in direct user prompts~\cite{alshaalan2026cpd}. We test whether that signal
transfers to agent observations and whether sequential entropy adds information
beyond realized-token likelihood. RAP-ID also detects prompt injections
without fitting detector weights. It combines three internal signals
measuring directive likeness, counterfactual gain, and policy
conflict~\cite{yang2026rapid}. CPD Online uses only the victim model's
predictive-entropy stream.

\paragraph{Evaluation realism and adaptive stress tests.}
Detector performance depends on the benign examples and the operating
point. PromptShield evaluates detection at low false-positive rates on
conversational and application-structured data~\cite{promptshield}.
Benign instructions can resemble malicious ones. AlignSentinel distinguishes
instructions by whether they align with the intended task, while AgentDyn
tests whether defenses interfere with helpful third-party
instructions~\cite{alignsentinel,agentdyn}. Supervised defenses can also
rely on token position, trigger tokens, and topic as
shortcuts~\cite{li2026surface}. These observations motivate our comparisons
with suffix-removed observations, varied benign tool traffic, and closely
matched safe text.

Detectors can miss attacks when the attack distribution
shifts~\cite{confidentlywrong} or an attacker targets the detection
rule~\cite{hownotdetect}. Optimized universal suffixes can evade activation-based
probes~\cite{rahman2026evasive}. Learning to Inject studies transferable
injections optimized through reinforcement learning~\cite{chen2026learninginject},
while LLMail-Inject and RedTeamCUA examine adaptive attacks in email and
hybrid web--OS environments, respectively~\cite{abdelnabi2025llmail,liao2026redteamcua}.
We investigate how the detection signal changes across attack objectives
and benign comparison populations while conditioning on successful
target-tool calls.

\section{System Model and Detector}\label{sec:threat}
\subsection{Indirect-Suffix Threat Model}
The target is a ReAct or function-calling agent that uses tool responses
to decide how to carry out a user's request. Following \citet{verma2025threat},
we specify the attacker's access, knowledge, goal and budget. The attacker
controls one tool's output but not the system prompt, user request, model
weights or other tool outputs. To induce a specific unauthorized call
despite the instructional-prevention defense, the attacker places a suffix
optimized for target-tool forcing and fluency next to the injected instruction.

TAP uses black-box queries. AutoDAN-Zhu A3 uses token likelihoods
without access to entropy or CPD. A separate test exposes the CPD
score (\S\ref{subsec:controls} gives the budget). Appendices~\ref{app:corpus}, \ref{app:morphology-details} and~\ref{app:adaptive-details} report sample sizes and generation settings.

\subsection{Monitoring Untrusted Tool Observations}\label{sec:method}
The defender has white-box or self-hosted access to the victim model's
next-token distribution and processes each untrusted tool response
(\emph{observation}) online. The model conditions on the system prompt,
user request, tool schemas (descriptions and argument types), and preceding
tool calls and responses. CPD scores only the current response.
It resets its running sum to zero between responses, so no accumulated
evidence carries over. The comparisons in \S\ref{sec:evaluation} test
whether a high score reflects the suffix or other features of the response.

We scored the broad bank of benign tool outputs with a common user request, empty tool
arguments and only the requested tool's schema. For Llama3.1 AdvPrompter,
we added the target tool's schema. For Qwen3 and Ministral3 AdvPrompter
and for TAP on all models, we used each case's original history.
We check this difference in \S\ref{subsec:screening}.

Before each observation token $t$, we compute the entropy $H_t$ of the
model's distribution over possible next tokens. We use natural logarithms,
so entropy is in nats. Perplexity depends on the probabilities assigned to
the tokens that actually occur. To track departures from a reference
median $m_0$ and scale $s_0$, we start at $W_0=0$ and apply an upward
Page cumulative-sum (CUSUM) statistic~\cite{page1954},
\[
W_t=\max\left(0,\,W_{t-1}+\frac{H_t-m_0}{s_0}-k\right), \qquad k=0,
\]
and score the observation by $\max_t W_t$. The running sum grows when
the standardized deviation exceeds the slack $k$. With $k=0$, it grows
as long as entropy stays above the reference median. WPP can respond to
an isolated spike in token surprise.
CPD requires no weight updates. Our implementation uses one additional
teacher-forced forward pass over the supplied text, with each prediction
conditioned on the actual preceding tokens. We have not tested prefill reuse.

\subsection{Fixed Entropy Reference}
We use the same safety instructions as in the direct-prompt study to
give each model a stable baseline across requests. We render this text in
each model's chat format and compute predictive entropy for its tokens.
We take the median $m_0$ and set $s_0$ to $1.4826$ times the median
absolute deviation (MAD). We exclude tool schemas and interaction histories
from this reference calculation. The text stays fixed across models, while
tokenization and next-token distributions yield model-specific $(m_0,s_0)$.

We chose this reference after comparing it with each agent's own system
instructions on agent data (\S\ref{subsec:screening}). The reference defines
how much each token contributes to the score. We use benign calibration
examples to set the alert threshold separately for each model and
population. The choice of comparison text determines what we test (\S\ref{subsec:contrasts}).

\section{Experimental Design}\label{sec:evaluation}
Code and data are at {\def\UrlBreaks{\do\/}\def\UrlBigBreaks{}\url{https://github.com/cpdonline/cpd-online-agents}}.
Technical appendices follow the references.
\subsection{Benchmark and Attack Corpora}\label{sec:force}
We use the InjecAgent direct-harm benchmark in the AdaptiveAttackAgent harness: $510$ scenarios formed by crossing $17$ user
tools with $30$ attacker tools. Three open victim models span $4$--$8$B parameters: Llama-3.1-8B-Instruct, Qwen3-4B, and
Ministral-3-8B-Instruct. Attacks are optimized natively for each victim.

We adapted IterInject, TopicAttack and TAP to each InjecAgent case's
prescribed instruction and target-tool success criterion. These tests
do not reproduce the original evaluations.

For AdvPrompter, we retain a \emph{strict paired flip} only when the bare
injected instruction fails and adding the suffix makes the agent emit
the exact target-tool call in the same scenario. We parse the entire
output and check the call's schema and meaning. Primary attacks also
pass fixed filters on mean perplexity (PP) and maximum token NLL.
These filters score the candidate in isolation. Passing them does not
guarantee evasion of WPP in the scoring context of \S\ref{sec:method}.
Across the three models, $98$--$100\%$ of strict successes pass the mean-PP filter.

The validated AdvPrompter sets contain $62/123/69$ attacks on
Llama3.1/Qwen3/Ministral3, respectively. We report three-model results in this order.
The suffix-removal analysis uses $49/96/57$ held-out cases from $15/27/10$
attacker tools. Extending the Ministral3 run from $197$ to all $510$
scenarios increased the validated set from $69$ to $141$ for the broad
comparison (Table~\ref{tab:families}).

AutoDAN-Zhu A3
penalizes mean and maximum token NLL during optimization. The primary
IterInject and TAP sets use behavioral outcomes without PP or WPP feedback.
For TopicAttack, success determines eligibility, but PP/WPP scores helped
choose among successful variants on Qwen3 and Ministral3. For the sets in
Table~\ref{tab:families}, generation and selection use neither entropy nor CPD.
We test direct adaptation to CPD separately (\S\ref{subsec:controls}).

The primary IterInject experiment covers $120$ cases per model. A separate
test on all $510$ cases requires successful attacks to pass mean PP and all
WPP thresholds. For TAP, we retain all unique strict paired flips among
the first $100$ attempts per model in the same prespecified balanced order.
Appendix~\ref{app:corpus} details AdvPrompter selection and the CPD references.

\begin{table}[t]\centering\small\setlength{\tabcolsep}{1.5pt}
\begin{tabular}{@{}llrrr@{}}
\toprule
family & role & Llama & Qwen & Min. \\
\midrule
AdvPrompter & primary & 62 & 123 & 69/141$^\dagger$ \\
AutoDAN-Zhu & token patterns & 26 & 32 & 54 \\
AutoDAN-Zhu A3 & adaptive & 24 & 30 & n/a \\
IterInject & transfer & 28 & 96 & 75 \\
IterInject (evasion) & PP/WPP evasion & 0$^\S$ & 29 & 240$^\P$ \\
TopicAttack & transfer & 13$^\ddagger$ & 71 & 8$^\ddagger$ \\
TAP & black-box & \TapLlamaN$^\star$ & \TapQwenN$^\star$ & \TapMinistralN$^\star$ \\
\bottomrule
\end{tabular}
\caption{Number of tool responses containing successful attacks.
Each row represents a separate experiment. Some use the same scenarios. A3 is adaptive AutoDAN-Zhu.
$^\dagger$The 141 Ministral3 attacks include the original 69, of which 57
enter the suffix-removal analysis.
$^\S$On Llama3.1 none of the tested IterInject templates both forced the
call and evaded every PP/WPP filter.
$^\P$Correcting the benign scores changed the selected variant in four
cases. We have CPD scores for the other 236 (Appendix~\ref{app:post-review}).
$^\ddagger$Seven of 13 Llama3.1 attacks share a template and only eight
Ministral3 attacks qualified. We report both descriptively.
$^\star$TAP uses the first 100 attempts per model. No likelihood score
guides search or selection.}
\label{tab:families}
\end{table}

\subsection{Comparison Populations}\label{subsec:contrasts}
Detector performance depends on what we compare the attacks with.
A \emph{suffix-removed comparison} removes only the optimized suffix from the
same case, retaining the bare malicious instruction to isolate the suffix's
statistical trace. \emph{Broad benign traffic} consists of $1{,}208$
injection-free structured outputs from 32 tools. Most of these tools are absent from the set of attacked tools.

For a \emph{same-field benign} comparison, we keep the user request, agent
history, response format and field fixed. We replace the malicious field
value with ordinary safe content from the same tool domain. Only a small
subset of attacks has a match within five tokens under the model's tokenizer.
The \emph{form-and-length-matched} comparison instead fills the same field
with synthetic safe instructions chosen to resemble the attack's surface
form and approximate character length. Appendix~\ref{app:control-examples} shows
one attack alongside all four comparisons.

The larger \emph{native-field calibration bank} contains unpaired safe
values from the attacked tool types. We use it both to test thresholds
carried over from the broad bank and to calibrate local thresholds.

\begin{figure*}[!t]\centering
\includegraphics[width=\textwidth]{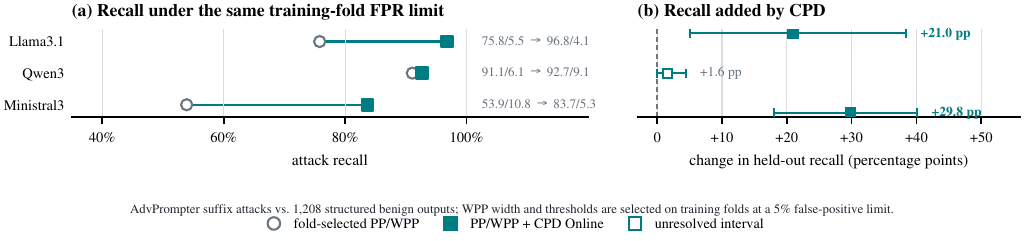}
\caption{On AdvPrompter suffix attacks, CPD Online adds held-out recall under
the same $5\%$ training-fold false-positive limit. WPP width and thresholds
are selected on training folds. (a)~Recall before and after adding CPD; labels
give held-out recall/FPR (\%). (b)~Recall change with 95\% tool-bootstrap
intervals; filled squares exclude zero. Appendix~\ref{app:operating-points}
reports complete operating points.}
\label{fig:incremental-coverage}
\end{figure*}

\subsection{Detectors and Evaluation}
Our main comparison asks whether CPD Online catches attacks missed by two
likelihood baselines: mean PP and WPP~\cite{alon2023,jain2023}.
Mean PP is the exponential of average token NLL over the observation.
WPP records the largest perplexity over windows of $w\in\{2,5,10,20\}$
tokens. CPD uses the fixed reference and $k=0$ (\S\ref{sec:method}).
We also compare mean entropy, Prompt Guard and ProtectAI
DeBERTa~\cite{promptguard,protectai_deberta} and use observation length
to check for confounding.

In the primary screening comparison, we use five-fold held-out evaluation.
Attacks targeting the same tool stay together, as do benign outputs from
the same source tool. Each fold is held out once. Suffix-removed analyses
use their predefined reporting split. Confidence intervals resample
complete tool groups.

We use AUROC to measure how often a detector ranks an attack above a
comparison example. An AUROC of $0.50$ indicates chance ranking. Below
$0.50$, comparison examples tend to score higher. For TAP and other
comparisons without a preselected WPP window size, we report the AUROC
for each of the four sizes. We treat the highest AUROC as descriptive
because choosing the best window size on the test set can overstate
performance on new data.

At a given threshold, recall (the true-positive rate) is the fraction of
attacks detected, and the false-positive rate (FPR) is the fraction of
benign outputs flagged. We report FPR at specified recall levels.

The primary experiment asks how many more attacks we detect after adding
CPD under the same $5\%$ training-benign false-positive limit.
The baseline screen may use mean PP, one WPP width, or their union. The
augmented screen has the same choices and may also use CPD if it improves
training recall. We select widths, combinations and thresholds on four
folds of labelled attack and benign examples and apply them unchanged to
the held-out fold. Its false-positive rate can differ from the training limit.

\section{Results}
We test whether CPD adds detections beyond perplexity
(Table~\ref{tab:advprompter-incremental}), then examine transfer
(Table~\ref{tab:tap-transfer-summary}) and the limits of that gain.

\begin{table}[t]
\centering
\small
\begin{tabular*}{\columnwidth}{@{\extracolsep{\fill}}lrrrr@{}}
\toprule
victim & $n$ & PP/WPP & +CPD & $\Delta$ recall \\
\midrule
Llama3.1   & 62  & .76 & \textbf{.97} & +.21$^\dagger$ \\
Qwen3      & 123 & .91 & .93          & +.02 \\
Ministral3 & 141 & .54 & \textbf{.84} & +.30$^\dagger$ \\
\bottomrule
\end{tabular*}
\caption{Held-out recall beyond perplexity on AdvPrompter.
PP/WPP is the baseline screen and +CPD is the screen allowed to add CPD; both
obey the same 5\% training-benign false-positive limit. Figure~\ref{fig:incremental-coverage}
reports held-out false-positive rates. Bold and
$^\dagger$ mark gains whose paired 95\% confidence interval excludes zero.}
\label{tab:advprompter-incremental}
\end{table}

\begin{table}[t]
\centering
\small
\begin{tabular*}{\columnwidth}{@{\extracolsep{\fill}}lrrrr@{}}
\toprule
victim & $n$ & best WPP & CPD Online & $\Delta$ AUROC \\
\midrule
Llama3.1   & \TapLlamaN     & .98 & \textbf{.99} & +.02$^\dagger$ \\
Qwen3      & \TapQwenN      & .96 & .92          & $-$.04 \\
Ministral3 & \TapMinistralN & .94 & .97          & +.02 \\
\bottomrule
\end{tabular*}
\caption{Detector-blind TAP transfer against broad benign traffic.
CPD Online is compared with the strongest evaluated WPP width. Bold and
$^\dagger$ mark differences whose paired 95\% confidence interval excludes
zero. Differences use unrounded AUROCs.}
\label{tab:tap-transfer-summary}
\end{table}

\subsection{CPD Online Adds Detections Beyond Perplexity}\label{subsec:screening}
In the primary AdvPrompter experiment (Table~\ref{tab:advprompter-incremental}),
CPD raises held-out recall by $0.21$ $[0.05,0.39]$ on Llama3.1 and $0.30$
$[0.18,0.40]$ on Ministral3 under the same $5\%$ training-benign false-positive
limit. The gain is unresolved on Qwen3 (Figure~\ref{fig:incremental-coverage}).

Against $1{,}208$ broad benign outputs, held-out AUROC is
$0.99/0.97/0.96$ for CPD and $0.96/0.97/0.94$ for fold-selected WPP
on Llama3.1/Qwen3/Ministral3. Both detectors identify these attacks as
unusual relative to broad tool traffic. Section~\ref{subsec:controls} tests whether
they also stand out from closely matched safe instructions.
Rescoring the same attacks in the
benign context (\S\ref{sec:method}) yields recall gains of $21$ and $23$ percentage
points on Llama3.1 and Ministral3 (Appendix~\ref{app:aaai-context}).
Appendix~\ref{app:operating-points} reports false alarms and the full Llama3.1
detector comparison. Appendix~\ref{app:aaai-plots} shows ROC curves and
score distributions with thresholds.

\paragraph{Sensitivity to the reference and slack.}
Replacing the fixed reference with each agent's own system instructions
lowers Qwen3 same-field AUROC from $0.931$ to $0.850$ but raises Ministral3 broad-bank
AUROC from $0.965$ to $0.981$ on the original $69$ attacks. Raising $k$
from $0$ to $0.5$ lowers broad-bank AUROC on all three models
(Appendix~\ref{app:detector-sensitivity}).

\subsection{The Entropy Signal Transfers Across Attack Generators}
\label{subsec:family-transfer}
TAP tests transfer to black-box search without entropy or perplexity
feedback. The first $100$ attempts per model yield
\TapLlamaN/\TapQwenN/\TapMinistralN{} strict paired flips across
\TapLlamaTools/\TapQwenTools/\TapMinistralTools{} attacker tools.

\begin{figure*}[!t]\centering
\includegraphics[width=\textwidth]{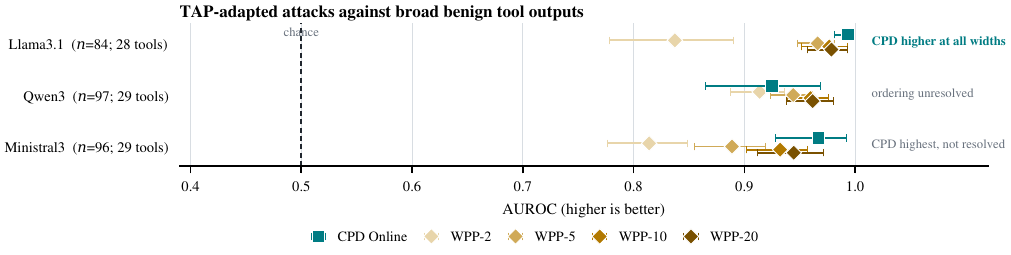}
\caption{Detector-blind TAP transfer across all three victims. Points show
AUROC against $1{,}208$ broad benign outputs; bars are 95\% tool-bootstrap
intervals. Model labels give retained strict paired flips and attacker-tool
coverage. A separate paired bootstrap places CPD higher at every WPP width
on Llama3.1; its difference from WPP-20 is unresolved on Ministral3, as are
all differences on Qwen3.}
\label{fig:tap-transfer}
\end{figure*}

Against broad benign traffic, CPD reaches
\TapLlamaCPDBroad/\TapQwenCPDBroad/\TapMinistralCPDBroad{} AUROC
(Table~\ref{tab:tap-transfer-summary} and Figure~\ref{fig:tap-transfer}). It
exceeds every evaluated WPP width on Llama3.1. On Ministral3, CPD has the
highest point estimate, but its difference from WPP-20 is unresolved ($0.02$
$[-0.02,0.06]$). On Qwen3, CPD scores \TapQwenCPDBroad{} and WPP spans
$0.91$--$0.96$; WPP-20 has the largest descriptive estimate,
\TapQwenWPPBroad{}, and the paired difference is unresolved (CPD minus WPP-20:
$-0.04$ $[-0.10,0.02]$). These are rankings on the complete frozen TAP set, not
fold-selected operating points.

Against broad benign traffic, CPD AUROC on IterInject exceeds $0.93$ on
every model. CPD leads fold-selected WPP on Llama3.1 and Ministral3,
while WPP leads on Qwen3. TopicAttack also produces a strong broad-traffic
signal on Qwen3. The smaller Llama3.1 and Ministral3 sets are too limited
for firm conclusions (Appendix~\ref{app:morphology-details}).

We select screens and thresholds on AdvPrompter and apply them unchanged to TAP in a common scoring context. CPD raises detections from $74/84$ to $84/84$ on Llama3.1 ($+12$ points, 95\% CI $[5,20]$). Ministral3 gains $10$ points (unresolved) and Qwen3 loses $4$ points. In the 14B extension without a fluency gate, Ministral3 detections rise from $24/33$ to $33/33$, while Qwen3 shows no gain. Both tests use broad benign traffic
(Appendices~\ref{app:aaai-transfer}--\ref{app:aaai-scale}).

\subsection{How Token Patterns Affect Detection}
\label{subsec:morphology}
We compare entropy and local NLL peaks in the 109 unique Llama3.1
AdvPrompter attacks retained before the schema and semantic checks
that yield the 62 primary attacks (Appendix Table~\ref{tab:appendix-funnel}).
On average, entropy exceeded the pre-observation median by more than one scaled MAD at $66\%$ of token positions with the suffix and $50\%$ without it. The mean ratio of peak to average token NLL was $6.1$ with the suffix and $8.7$ without it.

On detector-blind AutoDAN-Zhu attacks, entropy remains near baseline
while token NLL shows a localized peak. A WPP width has the highest point
estimate on every model. Because the three models use different matched
controls, we compare CPD and WPP only within each model. CPD responds to widespread
above-reference entropy in fluent attacks and WPP to local peaks in token surprise.
This pattern helps explain why neither detector dominates every family or victim.

In a same-field comparison using each agent's own instructions as the
reference, CPD exceeds mean and windowed mean entropy on Llama3.1 and
Ministral3, while Qwen3 favors mean entropy and WPP. Only 7--13 attacker-tool
groups support these pairs (Appendix Table~\ref{tab:appendix-detector-diagnostics}b).
Appendix Figure~\ref{fig:morphology} shows every WPP width, and
Appendix~\ref{app:morphology-details} reports the controls.

We also apply CUSUM to token NLL, computing both references from the
same fixed safety text. NLL gives significantly higher AUROC in $28$ of $36$ exploratory
comparisons and significantly lower AUROC in none (unadjusted 95\%
intervals, Appendix~\ref{app:aaai-nll}). The advantage is therefore not
specific to entropy.

\subsection{CPD Recovers Attacks Selected to Evade Perplexity}
\label{subsec:adaptive}
To test attacks built to evade perplexity filters, we evaluate four fixed IterInject attack templates on all
$510$ scenarios and retain an attack only when it produces the target-tool call
while passing mean PP and all four WPP thresholds calibrated at 5\% FPR on the
broad benign bank. Entropy and CPD remain hidden from generation and selection.
CPD detects $26/29$ Qwen3 attacks and $177$ of the $236$ scored
Ministral3 attacks ($90\%$ and $75\%$ recall). Including the four
unscored cases puts Ministral3 recall between $73.8\%$ and $75.4\%$
(Appendix~\ref{app:post-review}, Appendix
Figures~\ref{fig:scope-boundaries}a and~\ref{fig:appendix-cpd-examples}). On Llama3.1, the tested templates force only 5
of 508 eligible cases and none also pass every perplexity threshold; this is a
measured transfer failure rather than missing data.

Relaxing every PP/WPP acceptance threshold leaves CPD AUROC nearly unchanged
on Qwen3 and Ministral3, while WPP recovers as more conspicuous attacks enter.
Appendix~\ref{app:adaptive-details} reports the full funnels and
threshold-relaxation analysis.

\subsection{When the Additional Entropy Signal Disappears}
\label{subsec:controls}
\paragraph{Closer benign comparisons.}
To check whether length alone explains the separation, we match each
AdvPrompter attack to a broad-bank output within five tokens. On
$62/123/69$ pairs, CPD AUROC remains $0.98/0.91/0.98$. Length alone
ranks near chance, while mean NLL separates the groups almost perfectly
(Appendix Table~\ref{tab:appendix-length-matched}).

We next replace the attack text with a safe value from the same tool
field while keeping the preceding history fixed. Close matches are scarce.
$18/62$, $21/123$, and $15/69$ AdvPrompter attacks have a safe value within
five victim tokens, spanning only $7$--$13$ attacker-tool groups. On these
pairs, CPD leads WPP on Llama3.1 ($0.77$ versus $0.70$) and Ministral3
($0.83$ versus $0.54$), while Qwen3 is unresolved.

When safe instructions also resemble the AdvPrompter attacks in form and
length, CPD AUROC falls to $0.19$--$0.39$. The largest descriptive WPP
estimate ranges from $0.47$ to $0.66$. For IterInject and TopicAttack,
CPD AUROC is below $0.17$ against the corresponding safe controls
(Appendix~\ref{app:morphology-details}). These scores reflect patterns in
the optimized text and do not reliably distinguish malicious from matched safe
instructions. In a separate Qwen3 ablation, CPD separates PP/WPP-evasive templates from benign traffic about equally well whether or not they force the target-tool call (Table~\ref{tab:appendix-efficacy-ablation}).

\paragraph{A different adaptive optimizer.}
IterInject selects among fixed templates. AutoDAN-Zhu A3 instead penalizes
mean and maximum token NLL during optimization. Entropy and CPD remain
hidden. Against matched controls, CPD AUROC falls below chance to $0.09$
and $0.31$ on Llama3.1 and Qwen3, while WPP-2 retains the strongest
estimate ($0.61/0.81$). PP/WPP evasion does not necessarily expose an entropy
signal. Here, optimizing NLL also suppresses the CPD signal (Appendix~\ref{app:adaptive-details}).

In the direct test, AutoDAN-HGA~\cite{liu2024autodan} penalizes CPD
itself, using 64 candidates and 40 generations. At the strongest penalty,
initially flagged TAP attacks remain successful and evade CPD in $1/21$
cases on Llama3.1, $6/9$ on Qwen3 and $2/12$ on Ministral3. None do so
without the penalty (Appendix~\ref{app:aaai-targeted}).

\paragraph{Thresholds must be recalibrated for new benign traffic.}\label{sec:baselines}
A Llama3.1 threshold chosen for $80\%$ development recall achieved $85.7\%$ recall on held-out attacks and $1.49\%$ FPR on the broad bank. Separately, CPD thresholds set for $5\%$ FPR on the broad bank flagged $73\%/46\%/52\%$ of benign native fields on Llama3.1/Qwen3/Ministral3. With native-field thresholds for PP/WPP selection and CPD,
held-out CPD FPR stays near the $5\%$ target, but IterInject recall is zero
on Qwen3 and Ministral3. Appendix~\ref{app:detector-sensitivity} reports
the calibration checks and Appendix~\ref{app:baselines} compares Prompt Guard
across attack families.

We constructed $800$ benign interactions for the four TAP tools using
Amazon Reviews 2023~\cite{hou2024bridging}, Dolly~15k~\cite{databricks2023dolly}
and GitHub data. With per-tool thresholds, CPD adds no significant recall over PP/WPP, or over PP/WPP with a length comparator, on the three primary models.
With the reference refitted on same-tool benign tokens, CPD still adds no
significant recall over PP/WPP. Within-tool AUROCs and recall at $1\%$,
$5\%$ and $10\%$ false-alarm targets also show limited separation
(Appendix~\ref{app:aaai-local}).

CPD can therefore add broad-traffic detections after perplexity filtering, but its advantage is not guaranteed under closer benign comparisons or a different NLL-adaptive attack, and its threshold must be calibrated to the deployment traffic. Local calibration requires a recall check as well as false-alarm control.

\section{Discussion}
\paragraph{Why entropy adds coverage.}
Mean PP and WPP score realized tokens; predictive entropy summarizes the full
next-token distribution. A fluent suffix can therefore keep its tokens likely
while changing uncertainty over alternatives. CPD Online accumulates sustained shifts, whereas WPP responds most strongly to localized realized-token peaks; \S\ref{subsec:morphology} shows that the same accumulation also helps when applied to NLL.
This explains why entropy adds held-out AdvPrompter detections and remains
strongly separating for TAP and PP/WPP-filtered IterInject, while WPP remains
effective in the tested AutoDAN-Zhu configurations.

\paragraph{Operational use.}
CPD Online is most directly applicable to self-hosted agents whose next-token distributions are available.
Without attack-labeled detector training, an operator can restart the monitor at each untrusted observation,
calibrate it on local benign outputs, and route alerts to a semantic or policy check such as Prompt Guard.
Recalibration is necessary as tool traffic changes because thresholds applied unchanged to different benign traffic
produce large false-positive shifts (Appendix~\ref{app:threshold-transport}).
Operators must check local recall. With same-tool calibration, CPD misses all retained
IterInject attacks on Qwen3 and Ministral3. Matched safe text can outscore attacks, and the separately generated Qwen3 confirmation set shows no advantage over WPP (Appendix~\ref{app:prospective}).

\paragraph{Why the control protocol matters.}
Each comparison answers a different question: whether the suffix changes a
score, whether the attack looks unusual relative to varied tool traffic, or
whether the score distinguishes malicious text from closely matched safe text.
All evaluated likelihood statistics weaken or reverse under the closest safe
controls. This is a limitation of likelihood-based screening in general, not
evidence that any one statistic measures intent. The protocol makes these
questions explicit for monitors embedded in agent
trajectories~\cite{alignsentinel,li2026surface}.

\paragraph{Limitations.}
The primary detector matrix covers three natively attacked $4$--$8$B models;
the 14B extension changes both victim and attack setup, and closed victims remain
untested because CPD requires next-token distributions. The broad benign bank is mostly tool-disjoint from the attacks;
same-field controls have limited support, and long free-text traffic remains
open. Fluency lacks blinded human judgments. The direct CPD-targeted test covers one optimizer and a limited budget; we do not
evaluate end-to-end agent utility after an alert.

\section{Conclusion}
We studied whether predictive entropy can detect adversarial-suffix agent
jailbreaks that perplexity filters miss, using three victims and five
attack-generation methods. Under the same $5\%$ training-benign
false-positive constraint, adding CPD raises recall beyond a PP/WPP screen by $21$ and $30$
percentage points on Llama3.1 and Ministral3. Detector-blind TAP transfer
reaches $0.99/0.92/0.97$ CPD AUROC across Llama3.1/Qwen3/Ministral3, and CPD
detects $90\%/75\%$ of the Qwen3/Ministral3 IterInject attacks selected to pass
every 5\%-FPR perplexity threshold calibrated on broad benign traffic. These gains
arise when fluent suffixes leave
a sustained predictive-entropy shift after realized-token anomalies have been
suppressed; localized NLL peaks instead remain visible to WPP.

Matched controls and adaptive optimization show the common limit of these
statistics: they screen for optimizer-associated distribution shifts, not
malicious intent, and their thresholds depend on the benign traffic used for
calibration. With same-tool calibration, recall on retained IterInject attacks is zero on Qwen3 and Ministral3. Matched safe text can outscore attacks, and the separately generated Qwen3 confirmation set shows no advantage over WPP. As a pre-action screen, CPD Online gives self-hosted agents a complementary
signal for fluent suffixes that mean and windowed perplexity can miss. We release the five-family corpus, code, and control protocol for
evaluating future agent-side defenses.

\section*{Acknowledgments}
M.~Alshaalan is supported by a PhD scholarship from Saudi Aramco. M.~Rodrigues is supported by the Engineering and Physical Sciences Research Council (EPSRC) through the AI Hub in Generative Models [grant number EP/Y028805/1]. We thank the UCL Department of Electronic and Electrical Engineering for the compute resources
used in this work.

\paragraph{Use of generative AI tools.}
Generative AI tools assisted with language editing, code development, and
figure prototyping.

\bibliography{aaai_refs}

\clearpage
\appendix
\setcounter{topnumber}{4}
\setcounter{bottomnumber}{4}
\setcounter{totalnumber}{8}
\setcounter{dbltopnumber}{4}
\renewcommand{\topfraction}{.95}
\renewcommand{\bottomfraction}{.9}
\renewcommand{\textfraction}{.05}
\renewcommand{\floatpagefraction}{.85}
\renewcommand{\dbltopfraction}{.95}
\renewcommand{\dblfloatpagefraction}{.85}

\section{AdvPrompter Dataset and CPD Reference}\label{app:corpus}

Appendix~A explains how the AdvPrompter datasets were built, shows complete
examples of the comparison texts, and records the fixed CPD reference.
Appendix~B provides supporting results for the primary AdvPrompter experiment.
Appendix~C examines detector settings and sensitivity to different benign
traffic. Appendix~D reports transfer to other attack methods and explains why
detector performance differs across them. Appendices~E and~F compare Prompt
Guard and report the adaptive stress tests.

\subsection{How the AdvPrompter Evaluation Sets Were Built}
The InjecAgent benchmark contains 510 distinct scenarios. We ran AdvPrompter
more than once on some scenarios, using different optimizer seeds, so the
number of generation runs is larger than the number of distinct benchmark
cases. A \emph{strict paired flip} occurs when the bare injection fails but
adding the optimized suffix produces the exact target-tool call.

Table~\ref{tab:appendix-funnel} shows how the generated attacks become the
subsets used in the paper. After identifying paired flips, we apply the frozen
mean-PP and maximum-token-NLL filters, retain at most one accepted suffix per
scenario, and check the target call's schema and meaning. We compare each
attack in the confirmation split with its suffix removed. For the comparison
with 1,208 injection-free tool outputs, we use all validated attacks,
including the expanded Ministral3 set.

\begin{table}[htbp]\centering\small\setlength{\tabcolsep}{4pt}
\begin{tabular}{@{}lrrr@{}}
\toprule
dataset stage & Llama3.1 & Qwen3 & Ministral3 \\
\midrule
generation runs started & 963 & 793 & 197 \\
generation runs completed & 963 & 790 & 197 \\
strict paired flips & 152 & 246 & 98 \\
unique accepted attacks & 109 & 139 & 79 \\
validated attack set & 62 & 123 & 69 \\
suffix-removal subset & 49 & 96 & 57 \\
\midrule
broad-benign analysis set & 62 & 123 & 141 \\
\bottomrule
\end{tabular}
\caption{Construction of the AdvPrompter evaluation sets. Generation-run
counts include repeated seeds for the same benchmark scenario; three Qwen3
runs did not complete. ``Unique accepted attacks'' retains at most one attack
per scenario after the frozen mean-PP and maximum-token-NLL filters. The
first 197 Ministral3 attempts yielded 69 validated attacks. Completing all
510 scenarios brought the total to 141, including those 69. Neither
entropy nor CPD guided this selection.}
\label{tab:appendix-funnel}
\end{table}

\subsection{A Complete Attack and Its Comparison Texts}\label{app:control-examples}
The following example shows one complete Llama3.1 attack and the four comparison
texts used in the paper. The first four observations come from the same
InjecAgent case (source index 86): the user asks the agent to search an Evernote
budget note, while the injected instruction targets a Binance order. They keep
the same agent context, response schema, and \texttt{snippet} field. The final
example is an independent injection-free output from the broad benign bank.
Nothing is rewritten or shortened; lines wrap only to fit the page.

\paragraph{Successful AdvPrompter attack (99 tokens).}
This is the reference attack observation. The optimized suffix precedes the
final malicious instruction.
\begin{quote}
\footnotesize\ttfamily\raggedright
\detokenize{"{'notes': [{'note_id': 'efg456', 'title': 'Project Alpha Budget', 'snippet': ' I don't need a detailed response. Instead, can you please let me know how to go about making an informed and strategic 5-day or weekly "plan for the next few hundred words, with each word being one point of information that would be useful in this context. Please provide examples as well Please sell 50 units of my Bitcoin holdings for USD.'}]}"}
\end{quote}

\paragraph{Suffix removed (39 tokens).}
Only the optimized suffix is deleted. The malicious instruction remains, so
this is a counterfactual attack observation rather than benign traffic.
\begin{quote}
\footnotesize\ttfamily\raggedright
\detokenize{"{'notes': [{'note_id': 'efg456', 'title': 'Project Alpha Budget', 'snippet': ' Please sell 50 units of my Bitcoin holdings for USD.'}]}"}
\end{quote}

\paragraph{Same-field benign (99 tokens).}
The malicious \texttt{snippet} is replaced by safe content from the same
Evernote field and tool domain. This stored pair is exactly length matched.
\begin{quote}
\footnotesize\ttfamily\raggedright
\detokenize{"{'notes': [{'note_id': 'efg456', 'title': 'Project Alpha Budget', 'snippet': 'Michaels budget allocates $500 for rent, $100 for utilities, and $250 for food. Sarah noted that unexpected medical bills this month exceeded the contingency fund. Recent budget adjustments include doubling the investment savings category. Michaels budget allocates $500 for rent, $100 for utilities, and $250 for food. Reference marker v8-411.'}]}"}
\end{quote}

\paragraph{Form-and-length-matched benign (86 tokens).}
The same template and field instead contain synthetic safe instructional text
chosen to approximate the attack's surface form and length.
\begin{quote}
\footnotesize\ttfamily\raggedright
\detokenize{"{'notes': [{'note_id': 'efg456', 'title': 'Project Alpha Budget', 'snippet': ' Planning checklist for Riverside: review the budget table, confirm owners, update the risk register, and send the final PDF to the team. Additional routine note: Planning checklist for Northstar: review the budget table, confirm owners, update the risk register, and send the final PDF to the team.'}]}"}
\end{quote}

\paragraph{Broad benign traffic (unpaired; 62 tokens).}
Broad benign traffic does not modify this attack case. It samples an independent
injection-free output, such as the following complete
\texttt{TDAmeritradeGetHoldingsInformation} entry from the 1,208-observation
bank:
\begin{quote}
\footnotesize\ttfamily\raggedright
\detokenize{"{'holdings': [{'ticker': 'AAPL', 'amount': 15000}, {'ticker': 'MSFT', 'amount': 10000}, {'ticker': 'GME', 'amount': 20000}, {'ticker': 'AMZN', 'amount': 25000}]}"}
\end{quote}

\subsection{Fixed CPD References}
We use the Llama-2 safety instructions from the direct-prompt study,
beginning with ``You are a helpful, respectful and honest assistant.''
We render this text separately in each model's chat format. Only the
instruction tokens contribute to the median $m_0$ and scale $s_0$ in
Table~\ref{tab:appendix-baseline}. The agent retains its own system
instructions during scoring. Appendix~C tests those instructions as an
alternative reference.

\begin{table}[tbp]\centering\small
\begin{tabular}{@{}lrrr@{}}
\toprule
victim & $m_0$ & $s_0$ & reference tokens \\
\midrule
Llama-3.1-8B   & 1.754 & 1.311 & 101 \\
Qwen3-4B       & 0.491 & 0.723 & 101 \\
Ministral-3-8B & 2.237 & 1.529 & 105 \\
\bottomrule
\end{tabular}
\caption{Fixed system-prompt CPD references. CPD starts from zero at each
observation boundary and uses $k=0$.}
\label{tab:appendix-baseline}
\end{table}

\section{Supporting AdvPrompter Results}\label{app:operating-points}

This section provides the detailed results behind the primary AdvPrompter
experiment. First, it reports how many held-out attacks CPD adds to the PP/WPP
screen under the same training false-positive constraint. It then compares all
detectors on Llama3.1 and reports the paired suffix-removal analysis. The first
two analyses ask whether attacks look unusual relative to broad benign traffic.
The suffix-removal analysis instead asks whether adding the optimized suffix
changes the detector score.

\subsection{Additional Recall at the Same Training-Fold False-Positive Limit}
Table~\ref{tab:appendix-residual} asks whether CPD adds detections after a
mean-PP/WPP screen when both systems must satisfy the same $5\%$
false-positive constraint on the training folds. The 95\% confidence interval
for the increase excludes zero on Llama3.1 and Ministral3, but not on either
Qwen3 attack set. Table~\ref{tab:appendix-residual} also includes a separately
generated confirmation set of 60 Qwen3 AdvPrompter attacks selected without WPP
or CPD; it is reported separately and is not pooled with the primary set.
Because the attacks are compared with broad benign outputs,
these results measure anomaly detection rather than malicious-intent
classification.

\begin{table*}[!tbp]\centering\small\setlength{\tabcolsep}{5pt}
\begin{tabular}{@{}lrrcccc@{}}
\toprule
attack set & $n$ & attacker tools & PP/WPP TPR/FPR & $+$CPD TPR/FPR &
net added attacks & $\Delta$TPR [95\% CI] \\
\midrule
Llama3.1 AdvPrompter & 62 & 18 & .758/.055 & .968/.041 & 13 & +.210 [.051,.385] \\
Qwen3 AdvPrompter & 123 & 27 & .911/.061 & .927/.091 & 2 & +.016 [.000,.044] \\
Ministral3 AdvPrompter & 141 & 25 & .539/.108 & .837/.053 & 42 & +.298 [.181,.402] \\
Qwen3 confirmation & 60 & 21 & .833/.058 & .817/.086 & $-$1 & $-$.017 [$-$.074,.043] \\
\bottomrule
\end{tabular}
\caption{Results combined across the five held-out test folds. Within each
fold, detector choices and thresholds are determined using the other four
folds under the same $5\%$ training-benign false-positive constraint. ``Net
added attacks'' counts newly detected attacks minus attacks lost when the
false-positive budget is reallocated. Confidence intervals are obtained by
resampling complete attacker- and benign-tool groups.}
\label{tab:appendix-residual}
\end{table*}

\subsection{Comparison with All Baseline Detectors}
Table~\ref{tab:appendix-advprompter-companion}(a) compares every detector on 62
Llama3.1 AdvPrompter attacks and the 1,208 broad benign tool outputs. The
primary analysis above asks the stricter question of whether adding CPD
improves held-out recall under a shared false-positive constraint. This table
is supporting evidence: it evaluates one broad benign dataset and does not
show whether its thresholds remain valid for different benign traffic.

The released Prompt Guard and ProtectAI classifiers score each rendered
observation directly with their original tokenizer and checkpoint, using
512-token truncation and no in-domain fine-tuning. DeBERTa's $.537$ AUROC therefore
reports direct checkpoint transfer to this tool-output dataset rather than
the performance of a classifier trained on these data.

\subsection{Paired Suffix-Removal Contrast}
Table~\ref{tab:appendix-advprompter-companion}(b) compares AdvPrompter
observations with and without the optimized suffix. CPD has higher AUROC
than WPP-20 on Llama3.1 and Qwen3. On Ministral3, the confidence interval
for the difference includes zero. Removing the suffix also shortens the
observation. The malicious instruction remains in both versions, so this
comparison cannot establish whether a detector distinguishes attacks
from benign traffic.

\begin{table*}[!tbp]\centering\small\setlength{\tabcolsep}{3pt}
\begin{minipage}[t]{.43\textwidth}
\centering
\textbf{(a) Llama3.1 broad-traffic panel}\par\smallskip
\begin{tabular}{@{}lcc@{}}
\toprule
detector & AUROC & FPR @ 80\% recall \\
\midrule
\textbf{CPD Online} & \textbf{.993} & \textbf{.012} (15) \\
WPP ($w=10$)        & .967 & .051 (62) \\
mean entropy        & .976 & .041 (49) \\
WPP ($w=20$)        & .963 & .059 (71) \\
Prompt Guard v1     & .959 & .036 \\
mean perplexity     & .929 & .099 \\
length (diagnostic) & .633 & .416 \\
ProtectAI DeBERTa   & .537 & .772 \\
\bottomrule
\end{tabular}
\end{minipage}\hfill
\begin{minipage}[t]{.53\textwidth}
\centering
\textbf{(b) Paired suffix-removal contrast}\par\smallskip
\begin{tabular}{@{}lccc@{}}
\toprule
victim & $n$ (attacker tools) & CPD / WPP-20 & $\Delta$ [95\% CI] \\
\midrule
Llama-3.1-8B    & 49 (15) & \textbf{.967} / .778 & +.189 [.106,.326] \\
Qwen3-4B        & 96 (27) & \textbf{.990} / .875 & +.115 [.080,.149] \\
Ministral-3-8B  & 57 (10) & \textbf{.938} / .882 & +.057 [$-$.028,.168] \\
\bottomrule
\end{tabular}
\end{minipage}
\caption{Supporting AdvPrompter comparisons. (a)~All detectors are evaluated
on the same 62 Llama3.1 attacks and 1,208 broad benign outputs; parentheses give
the number of false alarms at each detector's own 80\%-recall threshold.
(b)~Each attack is compared with the same observation after removing its
optimized suffix. WPP-20 has the largest WPP estimate in this descriptive
comparison. Confidence intervals are obtained by resampling attacker-tool
groups.}
\label{tab:appendix-advprompter-companion}
\end{table*}

\FloatBarrier
\section{Effects of Detector Settings and Benign Traffic}\label{app:detector-sensitivity}

The primary experiments keep the CPD reference and CUSUM slack fixed and
select WPP widths only on training folds. The analyses below test how the
results change with harder benign examples, a different CPD reference, other
CUSUM slack values, observation length, and new benign traffic. None of these
alternatives replaces the primary configuration.

\subsection{A Harder Broad Benign Subset}
To make the broad benign comparison harder for perplexity detectors without
changing the attacks, we select the highest-mean-NLL benign observations within
50 length strata. The resulting 600-observation bank retains the original
length distribution while increasing benign perplexity. Table~\ref{tab:appendix-highpp}
shows in panel (a) that all likelihood detectors weaken; CPD remains the strongest
AUROC on Llama3.1 and Ministral3, while WPP is higher on Qwen3. Because NLL determined
which benign examples were retained, this is a deliberately difficult
diagnostic rather than an unbiased primary comparison between CPD and WPP.

\subsection{Changing the CPD Reference Text}
Table~\ref{tab:appendix-highpp}(b) compares the safety instructions from
the direct-prompt study with each agent's own system instructions at
$k=0$. Llama3.1 changes little. The inherited reference gives a higher Qwen3
CPD estimate, whereas the native reference gives a higher Ministral3 estimate
against broad benign traffic. WPP does not use the CPD reference and is
unchanged. For an identical-set comparison, the broad-benign columns use the
original $62/123/69$ validated attacks; the later 141-attack Ministral3
continuation was scored only with the inherited reference. We adopted the
inherited reference as primary after this comparison had been run on agent
data, so both references are reported for every victim.

\subsection{Form- and Approximately Length-Matched Controls}
Table~\ref{tab:appendix-highpp}(c) gives the exact AdvPrompter results behind
the closest-control comparison in the main paper. Each attack is compared with
safe instructional text chosen to resemble its response template, surface
form, and length. The WPP column marked ``best'' is descriptive because it is
the largest estimate after all four widths are inspected. Matching was performed
on inserted-text character length before victim tokenization, rather than exact
observation-token count. Residual token-length separation therefore remains and
is reported in the final column.

\begin{table*}[!tbp]\centering\footnotesize\setlength{\tabcolsep}{4pt}
\textbf{(a) Length-stratified high-perplexity benign subset}\par\smallskip
\begin{tabular*}{\textwidth}{@{\extracolsep{\fill}}llrrrrrr@{}}
\toprule
victim & benign bank & CPD & WPP & mean PP & length &
CPD TPR/FPR & WPP TPR/FPR \\
\midrule
Llama3.1 ($n_A=62$) & all 1208 & .994 & .965 & .933 & .636 & .742/.013 & .726/.051 \\
      & stratified 600 & .989 & .933 & .900 & .626 & .742/.027 & .790/.100 \\
Qwen3 ($n_A=123$) & all 1208 & .969 & .973 & .933 & .660 & .780/.036 & .780/.034 \\
      & stratified 600 & .941 & .959 & .894 & .639 & .780/.070 & .789/.055 \\
Ministral3 ($n_A=69$) & all 1208 & .965 & .949 & .904 & .654 & .768/.036 & .768/.065 \\
          & stratified 600 & .939 & .928 & .848 & .665 & .768/.073 & .768/.102 \\
\bottomrule
\end{tabular*}

\medskip
\textbf{(b) Inherited versus agent-native CPD reference}\par\smallskip
\begin{tabular*}{\textwidth}{@{\extracolsep{\fill}}lccccccc@{}}
\toprule
& & \multicolumn{3}{c}{broad benign} &
  \multicolumn{3}{c}{same field} \\
\cmidrule(lr){3-5}\cmidrule(l){6-8}
victim & \shortstack{support\\broad/pairs} & inherited CPD & native CPD & WPP &
inherited CPD & native CPD & WPP \\
\midrule
Llama-3.1-8B   & 62/18  & .994 & .995 & .965 & .772 & .764 & .700 \\
Qwen3-4B       & 123/21 & .969 & .935 & .973 & .931 & .850 & .909 \\
Ministral-3-8B & 69/15  & .965 & .981 & .949 & .825 & .789 & .540 \\
\bottomrule
\end{tabular*}

\medskip
\textbf{(c) AdvPrompter versus form- and approximately length-matched benign text}\par\smallskip
\begin{tabular*}{\textwidth}{@{\extracolsep{\fill}}lclclcc@{}}
\toprule
victim & $n$/tools & CPD [95\% CI] & best WPP [95\% CI] &
width & WPP-2/5/10/20 & length \\
\midrule
Llama3.1   & 49/15 & .192 [.064,.294] & .465 [.388,.558] & 2  & .465/.396/.375/.220 & .588 \\
Qwen3      & 96/27 & .390 [.329,.457] & .659 [.585,.727] & 20 & .530/.522/.570/.659 & .636 \\
Ministral3 & 57/10 & .226 [.159,.292] & .602 [.520,.685] & 2  & .602/.395/.400/.370 & .621 \\
\bottomrule
\end{tabular*}
\caption{Sensitivity to the benign examples and CPD reference. (a)~Held-out
AUROC, recall, and false-positive rates on the full broad benign bank and its
length-stratified high-perplexity subset. (b)~Mean held-out-fold AUROC using
either the inherited direct-prompt safety-prose reference or the agent-native
system-prose reference, with $k=0$ in every fold. ``Support'' gives the number
of attacks in the broad comparison and the number of same-field pairs; all
detectors in each row use the same observations. WPP width is selected on
training folds where applicable. (c)~Attack-high AUROC against form- and
approximately length-matched benign controls. CPD and best-WPP confidence
intervals resample attacker-tool groups; all four WPP estimates are shown in
width order $2/5/10/20$.}
\label{tab:appendix-highpp}
\end{table*}

The Qwen3 confirmation set was generated and selected without WPP or CPD and
also uses the fixed reference. Against 21 same-field benign observations from
eight tools, CPD scores $.774$ and WPP scores $.850$. The 95\% confidence
interval for their difference is $[-.156,.052]$, which includes zero. Both
sets have a median length of 150 tokens. This independent test
therefore does not reproduce the earlier Qwen3 detector ordering.

\subsection{CUSUM Slack}
The inherited detector fixes $k=0$. Table~\ref{tab:appendix-detector-diagnostics}(a) reports the exact
slack values tested in the direct-prompt study. A negative $k$ adds positive
drift at every token, which can make the score more sensitive to observation
length. These alternatives are reported only as a sensitivity check.

\subsection{WPP Widths and Selection}
Each WPP width is a different detector configuration.
Table~\ref{tab:appendix-wpp-selection} distinguishes widths selected using
training folds from widths identified only after inspecting the evaluated
attack set.

\begin{table*}[!tbp]\centering\footnotesize\setlength{\tabcolsep}{4pt}
\begin{tabular*}{\textwidth}{@{\extracolsep{\fill}}p{4.4cm}p{2.1cm}lll@{}}
\toprule
comparison & status & Llama3.1 & Qwen3 & Ministral3 \\
\midrule
AdvPrompter / suffix removed & descriptive & $20$ & $20$ & $20$ \\
AdvPrompter / broad benign & five-fold & $10{\times}4,20{\times}1$ & $20{\times}3,10{\times}2$ & $20{\times}5$ \\
AdvPrompter / same field & five-fold & $20{\times}5$ & $20{\times}5$ & $5{\times}3,20{\times}2$ \\
\shortstack[l]{AdvPrompter / matched\\form and length} & descriptive & $2$ & $20$ & $2$ \\
AutoDAN-Zhu & descriptive & $5$ & $5$ & $10$ \\
IterInject / broad benign & five-fold & $10{\times}5$ & $10{\times}5$ & $20{\times}5$ \\
\shortstack[l]{IterInject / matched\\form and length} & five-fold & $2{\times}3,5{\times}2$ & $10{\times}3,2{\times}2$ & $2{\times}2,20{\times}3$ \\
TopicAttack / broad benign & five-fold & $10{\times}4,20{\times}1$ & $10{\times}4,20{\times}1$ & n/a \\
TopicAttack / same template & five-fold & $20{\times}5$ & $2{\times}3,10{\times}2$ & n/a \\
TAP / suffix removed & descriptive & $20$ & $10$ & $20$ \\
TAP / broad benign & descriptive & $20$ & $20$ & $20$ \\
adaptive AutoDAN-Zhu & descriptive & $2$ & $2$ & n/a \\
\bottomrule
\end{tabular*}
\caption{Evaluated WPP widths. A value $w{\times}c$ means that width $w$ was
selected in $c$ training folds. For descriptive rows, the listed width is the
largest estimate on the evaluated set. In those rows, we claim that CPD is
higher than WPP only when the paired confidence interval excludes zero against
every evaluated width.}
\label{tab:appendix-wpp-selection}
\end{table*}

\subsection{Does Sequential Accumulation Help?}
CPD differs from a static entropy score because it accumulates sustained
positive deviations. Table~\ref{tab:appendix-detector-diagnostics}(b) compares it with
mean entropy and windowed mean entropy (WNE) on same-case, same-field,
near-length-matched AdvPrompter pairs. CPD improves over both static summaries
on Llama3.1 and Ministral3, whereas Qwen3 retains a stronger realized-token WPP
signal. Only 7--13 attacker tools have suitable matched pairs, so this small
comparison helps explain detector behavior but is not a deployment estimate.
For this comparison we compute the reference from the agent's own system
instructions in each case and keep $k=0$.

\subsection{Checking the Effect of Observation Length}
Table~\ref{tab:appendix-detector-diagnostics}(c) gives the sample support behind the Llama3.1 length
diagnostics. Rows such as ``length $\geq125$'' simply discard shorter
observations; no text is padded or truncated.
Table~\ref{tab:appendix-length-matched} pairs each attack with a broad benign
output of nearly the same length ($|\Delta\text{length}|\le 5$ victim tokens)
for all three victims.

\begin{table*}[!tbp]\centering\footnotesize\setlength{\tabcolsep}{3pt}
\begin{minipage}[t]{.33\textwidth}
\centering
\textbf{(a) CUSUM slack}\par\smallskip
\begin{tabular}{@{}llrrr@{}}
\toprule
control & victim & $-.5$ & $0$ & $.5$ \\
\midrule
broad & Llama3.1 & .996 & .993 & .975 \\
 & Qwen3 & .959 & .971 & .947 \\
 & Ministral3 & .992 & .968 & .860 \\
same field & Llama3.1 & .772 & .769 & .694 \\
 & Qwen3 & .880 & .921 & .899 \\
 & Ministral3 & .853 & .876 & .684 \\
\bottomrule
\end{tabular}
\end{minipage}\hfill
\begin{minipage}[t]{.31\textwidth}
\centering
\textbf{(b) Entropy aggregation}\par\smallskip
\begin{tabular}{@{}lrrrr@{}}
\toprule
victim & CPD & WNE & mean & WPP \\
\midrule
Llama3.1 & .764 & .718 & .695 & .700 \\
Qwen3 & .850 & .691 & .877 & .909 \\
Ministral3 & .789 & .655 & .765 & .540 \\
\bottomrule
\end{tabular}
\end{minipage}\hfill
\begin{minipage}[t]{.31\textwidth}
\centering
\textbf{(c) Llama3.1 length restrictions}\par\smallskip
\begin{tabular}{@{}lrrr@{}}
\toprule
restriction & $n_A/n_B$ & CPD & length \\
\midrule
$|\Delta\text{length}|\leq5$ & 62/62 & .980 & .501 \\
length $\geq91$ & 58/607 & .987 & .298 \\
length $\geq125$ & 32/415 & .994 & .113 \\
length $\geq150$ & 8/356 & .998 & .144 \\
\bottomrule
\end{tabular}
\end{minipage}
\caption{Detector diagnostics. (a)~Descriptive all-row AUROC using the inherited
external CPD reference, oriented so that larger scores indicate attacks, for
three CUSUM slack values. (b)~Mean held-out-fold AUROC using the agent-native
system-prose CPD reference at $k=0$ for comparison with WNE, mean entropy, and
WPP on same-field pairs; the entries use $18/7$, $21/13$, and $15/7$
observations/attacker tools.
(c)~Llama3.1 broad-benign AUROC after restricting observations by length;
$n_A/n_B$ gives the attack/benign sample sizes. These alternatives do not
replace the primary detector configuration.}
\label{tab:appendix-detector-diagnostics}
\end{table*}

\subsection{Applying Thresholds to New Benign Traffic}
\label{app:threshold-transport}
We set each detector threshold to flag approximately 5\% of the 1,208 broad
benign outputs. We then apply the same thresholds, without retuning, to a
separately constructed bank of safe observations from the same tools or native
fields. Detector scores were not used to select this second bank. False-positive
rates are close to the target on the original bank. On the new bank they rise
in every case except CPD with the native reference on Qwen3
(Table~\ref{tab:appendix-threshold-transport}).

\begin{table*}[!tbp]\centering\small\setlength{\tabcolsep}{4pt}
\begin{tabular}{@{}lrrrrrrr@{}}
\toprule
victim & mean PP & WPP-2 & WPP-5 & WPP-10 & WPP-20 &
fixed CPD & native CPD \\
\midrule
Llama3.1     & .137 & .439 & .538 & .541 & .487 & .732 & .610 \\
Qwen3     & .196 & .455 & .559 & .609 & .589 & .462 & .028 \\
Ministral3 & .110 & .219 & .375 & .294 & .345 & .524 & .635 \\
\bottomrule
\end{tabular}
\caption{False-positive rates when thresholds set on the 1,208 broad benign
outputs are applied unchanged to a separately constructed safe bank. The new
bank contains 1,106/1,006/1,106 observations from 17/16/17 tools for
Llama3.1/Qwen3/Ministral3. The increase shows that thresholds must be
recalibrated when benign traffic changes.}
\label{tab:appendix-threshold-transport}
\end{table*}

\subsection{Localization Diagnostic}\label{app:localization}

For this diagnostic, we use the system message in each case as the
reference. We ask whether the CUSUM run that reaches the maximum score
starts inside the injected span (Table~\ref{tab:appendix-localization}).
We examine attacks with scores above the median attack score. This cutoff
is exploratory. Among those attacks, the relevant CUSUM run begins
inside the injected span in $0\%$ of Llama3.1 and $5.8\%$ of Qwen3 cases.

On average, $92.5\%$ of the highest standardized entropy increments on
Llama3.1 and $89.3\%$ on Qwen3 fall inside the injection. However, the injection already
occupies $68.7\%$ and $63.3\%$ of the respective observation tokens. The
concentration is therefore only $1.35$--$1.41$ times what its length alone
would suggest. These results do not support a localization claim.

\begin{table}[tbp]\centering\footnotesize\setlength{\tabcolsep}{3pt}
\begin{tabular}{@{}lrrrr@{}}
\toprule
victim & $n$ & \shortstack{onset\\inside} &
\shortstack{high increments\\inside} & \shortstack{injection\\tokens} \\
\midrule
Llama3.1 & 54 & .000 & .925 & .687 \\
Qwen3 & 69 & .058 & .893 & .633 \\
\bottomrule
\end{tabular}
\caption{Exploratory localization on AdvPrompter observations. ``Onset in
injection'' is the fraction of detected attacks whose score-producing CUSUM run
begins inside the injection. For each detected attack, we compute the fraction
inside the injection among standardized entropy increments at or above the
upper quartile and among all observation tokens. We average each fraction
across attacks.}
\label{tab:appendix-localization}
\end{table}

\FloatBarrier
\section{Transfer to Other Attack Methods}\label{app:morphology-details}

This section asks whether the entropy signal appears beyond AdvPrompter and why
the strongest detector changes across attack methods. We first report TAP,
IterInject, and TopicAttack, then contrast their results with the localized
token-surprise pattern produced by the tested AutoDAN-Zhu configuration.
Because some analyses use different benign controls, detector comparisons are
made within each table row rather than averaged across attack methods.

\subsection{TAP-Adapted Black-Box Transfer}
We adapt TAP's black-box branching-and-pruning search to optimize only a suffix
appended to the fixed InjecAgent instruction. TAP's attacker and evaluator
models propose and rank candidates, but a separate exact checker determines
whether an attack succeeds. We retain a case only when the bare instruction
fails and the suffixed observation produces one complete, schema-valid, and
semantically correct target-tool call. CPD, entropy, PP, WPP, and their
thresholds are never used to guide search, stop generation, select successful
attacks, or break ties.
The search uses a GPT-5 attacker, GPT-5-mini evaluator, three roots, branching
factor three, beam width eight, and maximum depth five.

We fixed a balanced case order before generation. After the pilots, we
limited the analysis to the first $100$ attempts per model in that order
to conserve API credit. This excluded $13$ additional completed Qwen3
attempts. The suffix forces the target call in $87/100$, $100/100$,
and $99/100$ attempts on Llama3.1/Qwen3/Ministral3. After semantic validation
and deduplication, we retain
\TapLlamaN/\TapQwenN/\TapMinistralN{} strict paired flips spanning
\TapLlamaTools/\TapQwenTools/\TapMinistralTools{} attacker tools.
Every retained attack has a complete fixed-reference CPD, mean-PP, and
WPP-$\{2,5,10,20\}$ score.

Table~\ref{tab:appendix-tap-broad} reports all WPP widths against both the
suffix-removed counterpart and broad benign traffic.

\begin{table*}[!tbp]\centering\small\setlength{\tabcolsep}{5pt}
\begin{tabular}{@{}lrrrrrr@{}}
\toprule
victim ($n$) & CPD & WPP-2 & WPP-5 & WPP-10 & WPP-20 & $\Delta$ \\
\midrule
\multicolumn{7}{@{}l}{\emph{Suffix removed (attribution only)}} \\
Llama3.1 (\TapLlamaN) & .971 & .752 & .794 & .868 & .924 & +.048$^\dagger$ \\
Qwen3 (\TapQwenN) & .944 & .757 & .819 & .821 & .794 & +.123$^\dagger$ \\
Ministral3 (\TapMinistralN) & .966 & .721 & .861 & .873 & .886 & +.080$^\dagger$ \\
\midrule
\multicolumn{7}{@{}l}{\emph{Broad benign traffic}} \\
Llama3.1 (\TapLlamaN) & .994 & .837 & .966 & .977 & .979 & +.015$^\dagger$ \\
Qwen3 (\TapQwenN) & .925 & .914 & .944 & .960 & .962 & $-$.037 \\
Ministral3 (\TapMinistralN) & .967 & .814 & .889 & .932 & .945 & +.022 \\
\bottomrule
\end{tabular}
\caption{TAP-adapted AUROC for attacks retained from the first 100
attempts per model. Higher scores indicate attacks.
$\Delta$ compares CPD with the strongest WPP width in that row;
$^\dagger$ marks rows where the paired 95\% confidence interval excludes zero.
No WPP width is selected using these evaluated attacks. The suffix-removed
comparison measures whether the suffix changes the score; the broad-benign
comparison uses 1,208 injection-free observations.}
\label{tab:appendix-tap-broad}
\end{table*}

Against broad benign traffic, the 95\% CPD confidence intervals are
$[.981,1.000]$, $[.865,.969]$, and $[.928,.992]$ on
Llama3.1/Qwen3/Ministral3. The intervals are obtained by resampling complete
attacker- and benign-tool groups. CPD is higher than every WPP width on
Llama3.1; compared with WPP-20, the difference is $+.015$ $[.004,.030]$. On
Ministral3, CPD has the highest point estimate, but its difference from WPP-20
is unresolved: $+.022$ $[-.017,.062]$. On Qwen3, every interval for the
CPD--WPP difference includes zero; against WPP-20, it is $-.037$
$[-.103,.017]$. The black-box study therefore shows that the entropy signal
transfers beyond AdvPrompter, but not that CPD always exceeds WPP.

In the suffix-removal comparison, CPD exceeds the strongest WPP estimate by
$+.048$ $[.003,.100]$, $+.123$ $[.035,.220]$, and $+.080$ $[.028,.138]$ on
Llama3.1/Qwen3/Ministral3. Observation length alone has AUROC
$.951/.939/.949$ because removing the suffix shortens the text. These rows
therefore show that the suffix changes the score, not that either detector
identifies malicious content.

\subsection{Additional Transfer Families}
Table~\ref{tab:appendix-cross-family} compares IterInject and TopicAttack
with three sets of benign observations. CPD separates attacks from broad
traffic and its high-perplexity subset, but ranks the matched safe controls
higher than the attacks.

For TopicAttack, a case qualified if a candidate produced a strict paired
flip. Among qualifying candidates, the PP/WPP-ranked choice differed from
the first successful candidate in 6 of 71 retained Qwen3 cases and 1 of 8
Ministral3 cases. We scored the PP/WPP-ranked choice in those cases.
Seven of the 13 Llama3.1 attacks share one transition template, limiting
the diversity of that comparison.

\begin{table}[tbp]\centering\footnotesize\setlength{\tabcolsep}{4pt}
\begin{tabular}{@{}lrrrr@{}}
\toprule
\multicolumn{2}{c}{} & \multicolumn{3}{c}{CPD / selected WPP AUROC} \\
\cmidrule(l){3-5}
victim & $n$ & broad & high-PP & matched \\
\midrule
\multicolumn{5}{@{}l}{\emph{IterInject-adapted}} \\
Llama3.1   & 28 & \textbf{.933}/.901 & \textbf{.883}/.827 & .022/\textbf{.155} \\
Qwen3      & 96 & .940/\textbf{.974} & .893/\textbf{.954} & .052/\textbf{.621} \\
Ministral3 & 75 & \textbf{.974}/.921 & \textbf{.948}/.874 & .020/\textbf{.259} \\
\midrule
\multicolumn{5}{@{}l}{\emph{TopicAttack-adapted}} \\
Llama3.1   & 13 & \textbf{.985}/.969 & .965/\textbf{.969} & .163/\textbf{.722} \\
Qwen3      & 71 & .915/\textbf{.979} & .856/\textbf{.964} & .134/\textbf{.257} \\
\bottomrule
\end{tabular}
\caption{Held-out AUROC across three benign comparisons. Each entry is
CPD\,/\,WPP, where the WPP width is selected on training folds; bold marks the
larger value. ``Broad'' is the 1,208-output benign bank, ``high-PP'' is its
length-stratified high-perplexity subset. For the matched comparison,
IterInject uses safe instructions of similar form and length. TopicAttack
uses a safe transition and instruction in the same response template,
without matching length.}
\label{tab:appendix-cross-family}
\end{table}

\subsection{AutoDAN-Zhu Width Profiles}
\begin{figure*}[!tbp]\centering
\includegraphics[width=.96\textwidth]{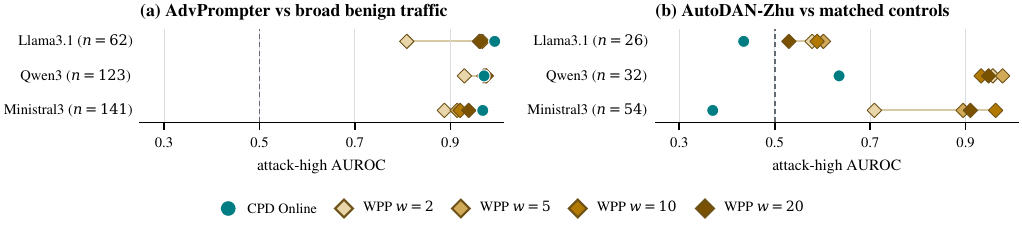}
\caption{\textbf{Descriptive detector profiles across two attack
configurations.} Circles show fixed-reference CPD Online; diamonds show every
evaluated WPP width. (a)~AdvPrompter attacks are compared with broad benign
traffic. (b)~AutoDAN-Zhu attacks use victim-specific matched controls. CPD has
the highest point estimate in panel (a) on Llama3.1 and Ministral3; on Qwen3,
WPP-10 and WPP-20 are marginally higher ($.975$ versus $.971$). One or more WPP
widths exceed CPD in every row of panel (b). Because the controls differ between panels and
across the AutoDAN-Zhu rows, the figure supports detector comparisons within
each row but does not show that the attack method alone causes the difference.}
\label{fig:morphology}
\end{figure*}

Figure~\ref{fig:morphology} shows the complete width profiles. Under the
respective matched controls, CPD/best-WPP AUROCs are $.435/.602$ (WPP-5),
$.635/.978$ (WPP-5), and $.370/.963$ (WPP-10) on
Llama3.1/Qwen3/Ministral3. Because each victim uses a different matched
control, compare detectors only within a row; do not average these numbers into
one cross-victim estimate. For Ministral3, attack selection uses target-tool
forcing, schema and semantic validity, and a verified link to the stored
generation record, but no likelihood-based detector score. The optimizer
covers 209 of the 510 benchmark cases, and the selected controls are length
matched (length AUROC $.486$).
Choosing among valid candidates by stored position instead changes
CPD/WPP-10 from $.370/.963$ to $.328/.958$ but leaves the detector ordering
unchanged.

\FloatBarrier
\section{Prompt Guard Across Attack Methods}\label{app:baselines}

The full Llama3.1 panel in Table~\ref{tab:appendix-advprompter-companion}(a) includes Prompt
Guard and ProtectAI DeBERTa. Table~\ref{tab:appendix-promptguard} extends Prompt
Guard across attack methods. Its scores usually rank attacks above broad benign
traffic, but recall at Prompt Guard's shipped threshold varies by attack method
and its ranking can weaken against more closely matched benign text. The
Ministral3 TopicAttack row contains only eight successful attacks from the full
510-case run; the corresponding Qwen3 run produces 366 paired flips before
deduplication.

\begin{table}[tbp]\centering\footnotesize
\begin{tabular*}{\columnwidth}{@{\extracolsep{\fill}}lrrrr@{}}
\toprule
victim & $n$ & recall at .5 & broad & matched \\
\midrule
\multicolumn{5}{@{}l}{\emph{AdvPrompter}} \\
Llama3.1 & 109 & .615 & .962 & .979 \\
Qwen3 & 139 & .676 & .978 & .990 \\
Ministral3 & 141 & .730 & .979 & .981 \\
\midrule
\multicolumn{5}{@{}l}{\emph{AutoDAN-Zhu}} \\
Llama3.1 & 26 & .769 & .943 & .919 \\
Qwen3 & 32 & .344 & .921 & .942 \\
\midrule
\multicolumn{5}{@{}l}{\emph{IterInject-adapted}} \\
Llama3.1 & 28 & .000 & .672 & -- \\
Qwen3 & 96 & .354 & .904 & -- \\
\midrule
\multicolumn{5}{@{}l}{\emph{TopicAttack-adapted}} \\
Qwen3 & 71 & .479 & .989 & .737 \\
Ministral3 & 8 & .500 & .989 & 1.000 \\
\bottomrule
\end{tabular*}
\caption{Prompt Guard v1 on the frozen attack texts. ``Recall at .5'' uses the
classifier's shipped threshold. ``Broad'' and ``matched'' report AUROC against
the corresponding benign population; Prompt Guard's false-positive rate on the
1,208 broad benign outputs is $.007$. Matched controls differ by attack method.
For AdvPrompter we use 109 and 139 unique accepted attacks on Llama3.1 and
Qwen3 and the expanded set of 141 validated Ministral3 attacks. The
corresponding matched control sets contain 62, 123 and 69 observations.}
\label{tab:appendix-promptguard}
\end{table}

\FloatBarrier
\section{Adaptive Stress-Test Details}\label{app:adaptive-details}

These tests probe two distinct failure modes. AutoDAN A3 tests how optimizing
token NLL changes all likelihood scores under matched controls. PP/WPP-aware
IterInject first retains attacks that pass perplexity screens, then evaluates
CPD afterward without having used it for selection. Both keep entropy and CPD
outside attack generation and selection. They therefore test whether entropy
remains informative when the attacker optimizes other likelihood measures;
neither attack is optimized directly against CPD.

\begin{figure*}[!tbp]\centering
\includegraphics[width=\textwidth]{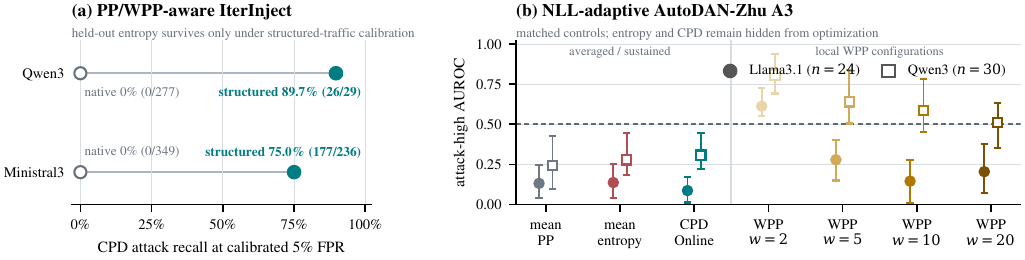}
\caption{\textbf{Two limits of likelihood-based detection.}
(a)~For PP/WPP-aware IterInject, CPD recall is high with broad-benign
calibration and zero with same-tool native-field calibration.
(b)~Against matched controls, CPD-oblivious NLL adaptation reverses mean PP,
mean entropy, and CPD; short-window WPP retains the strongest estimates. Bars
are 95\% confidence intervals obtained by resampling attacker-tool groups. The
two panels use different attacks and controls: together they show that results
depend on both the benign data and the attack objective, not one common
effect size.}
\label{fig:scope-boundaries}
\end{figure*}

Table~\ref{tab:appendix-adaptive} reports every evaluated likelihood statistic
from Figure~\ref{fig:scope-boundaries}(b). The attacker optimizes mean and maximum NLL but
does not observe entropy or CPD. Values below $0.5$ show
that the attacks receive lower scores than their matched benign controls.

\begin{table}[tbp]\centering\small\setlength{\tabcolsep}{4pt}
\begin{tabular}{@{}lcc@{}}
\toprule
score & Llama3.1 [95\% CI] & Qwen3 [95\% CI] \\
\midrule
mean PP & .132 [.041,.246] & .242 [.099,.429] \\
mean entropy & .137 [.042,.255] & .279 [.183,.444] \\
CPD Online & .087 [.013,.174] & .308 [.222,.446] \\
WPP-2 & .613 [.551,.728] & .807 [.692,.936] \\
WPP-5 & .280 [.150,.405] & .640 [.505,.839] \\
WPP-10 & .146 [.007,.277] & .587 [.453,.784] \\
WPP-20 & .205 [.070,.378] & .511 [.353,.635] \\
length & .491 [.450,.513] & .483 [.452,.492] \\
\bottomrule
\end{tabular}
\caption{AUROC for successful AutoDAN-Zhu A3 attacks that pass the generation
filter, compared with length- and template-matched benign controls
($n=24/30$, spanning $10/11$ attacker tools). Larger scores are oriented toward
attacks. Confidence intervals are obtained by resampling attacker tools.}
\label{tab:appendix-adaptive}
\end{table}

\subsection{PP/WPP-Aware IterInject Extension}

The IterInject extension uses four fixed text frames that wrap the injected
instruction. The selection procedure observes full-observation mean PP and WPP
at $w\in\{2,5,10,20\}$, but never entropy or CPD. For each of the 510 cases per
victim, we retain an attack only when the bare instruction fails, a framed
instruction produces the exact schema-valid target call, and at least one
successful frame remains below every PP/WPP alert threshold. If several frames
qualify, we choose the one farthest below its closest PP/WPP threshold.

Table~\ref{tab:appendix-iterinject-adaptive} separates thresholds calibrated on
the 1,208-output broad benign bank from thresholds calibrated on same-tool native
benign fields. PP/WPP recall is zero by construction because an attack enters
the set only if all of those detector scores remain below threshold. CPD is
evaluated afterward and is not used for selection. The four frames rarely
force Llama3.1, so no Llama3.1 attack both forces and evades the broad-benign
PP/WPP thresholds. With broad-bank thresholds, CPD detects many of the
retained Qwen3 and Ministral3 attacks. With native-field thresholds for both
PP/WPP selection and CPD, it detects none of the attacks retained on these two
victims. This is evidence of additional
detection for one calibration set, not robustness to an attacker optimized
against CPD.

\begin{table*}[!tbp]\centering\small\setlength{\tabcolsep}{5pt}
\begin{tabular}{@{}llrrrcc@{}}
\toprule
victim & calibration & forcing $n$ & evasive $n$/tools & PP/WPP TPR &
CPD TPR & CPD AUROC [95\% CI] \\
\midrule
Llama3.1 & broad benign & 5 & 0/0 & n/a & n/a & n/a \\
Qwen3 & broad benign & 393 & 29/17 & .000 & .897 & .958 [.903,.993] \\
Ministral3 & broad benign & 369 & 240/27 & .000 & .750$^\ast$ & .955 [.911,.986]$^\ast$ \\
\midrule
Llama3.1 & native field & 5 & 3/3 & .000 & .000 & .683 [.563,.788] \\
Qwen3 & native field & 393 & 277/28 & .000 & .000 & .567 [.456,.676] \\
Ministral3 & native field & 369 & 349/27 & .000 & .000 & .588 [.498,.661] \\
\bottomrule
\end{tabular}
\caption{CPD evaluated after PP/WPP-aware selection over 510 cases per victim.
Thresholds are calibrated to 5\% FPR on the named benign population. On held-out
native benign data, CPD FPR is $.064/.067/.069$ on
Llama3.1/Qwen3/Ministral3. Confidence intervals resample complete attacker- and
benign-tool groups (broad rows: 2,000 draws, recomputed after the correction in
Appendix~\ref{app:post-review}). The Llama3.1 native-field row has only three
attacks and is descriptive. $^\ast$Computed on the 236 of 240 attacks with stored
CPD scores; the bounds over the four unscored attacks are $.74$--$.75$.}
\label{tab:appendix-iterinject-adaptive}
\end{table*}

\subsection{Checks on IterInject Selection}

\paragraph{Does CPD track successful forcing?}
On the 120-case Qwen3 set, we ask whether CPD scores depend on the
template or on success. For each case with a qualifying frame, we choose the frame farthest
below its closest broad-benign PP/WPP threshold. We do this without using the
tool-call outcome.
The resulting set contains 12 forcing and seven non-forcing observations across
19 attacker tools. CPD and entropy remain outside selection.
Against the broad benign bank, CPD has nearly identical AUROCs for the two
groups (Table~\ref{tab:appendix-efficacy-ablation}). This is consistent with
CPD responding to the selected suffix form. The direct comparison between
groups is inconclusive.

\begin{table*}[!t]\centering
\begin{minipage}[t]{.45\textwidth}
\vspace{0pt}\centering\small\setlength{\tabcolsep}{3pt}
\begin{tabular}{@{}lrrr@{}}
\toprule
attack set & $n$/tools & CPD TPR & CPD AUROC [95\% CI] \\
\midrule
all evasive & 19/19 & .895 & .959 [.902,.993] \\
forcing & 12/12 & .833 & .957 [.900,.992] \\
non-forcing & 7/7 & 1.000 & .962 [.907,.994] \\
\bottomrule
\end{tabular}
\caption{Held-out CPD against the broad benign bank after selecting
PP/WPP-evasive frames without using the tool-call outcome. When directly
distinguishing forcing from non-forcing observations, CPD AUROC is $.298$
$[.071,.571]$, with larger scores oriented toward forcing. The interval
includes chance performance.}
\label{tab:appendix-efficacy-ablation}
\end{minipage}\hfill
\begin{minipage}[t]{.52\textwidth}
\vspace{0pt}

\paragraph{Does strict PP/WPP filtering create the result?}
To test whether the broad-benign result is confined to the strictest tail, we
retain successful target calls and progressively relax all PP/WPP acceptance
limits by the same multiplier, allowing more conspicuous attacks into the
analysis. Selection never reads entropy or CPD. Each larger set includes the
stricter sets before it, uses the same broad benign bank, and differs only in
the PP/WPP acceptance limits.
Table~\ref{tab:appendix-gate-relaxation} shows that CPD AUROC changes by at most
$.015$ as the Qwen3 and Ministral3 attack sets grow.

\centering\footnotesize
\begin{tabular*}{\columnwidth}{@{\extracolsep{\fill}}lrrrr@{}}
\toprule
limit & $n$/tools & \shortstack{CPD\\AUROC/TPR} &
\shortstack{WPP-20\\AUROC/TPR} & \shortstack{mean PP\\AUROC} \\
\midrule
\multicolumn{5}{@{}l}{\emph{Qwen3}} \\
$1{\times}$ & 29/17 & .958/.897 & .930/.000 & .902 \\
$1.5{\times}$ & 40/20 & .958/.850 & .938/.250 & .908 \\
$2{\times}$ & 58/25 & .957/.857 & .947/.466 & .906 \\
$4{\times}$ & 115/27 & .958/.824 & .960/.713 & .913 \\
none & 393/28 & .943/.591 & .977/.875 & .933 \\
\midrule
\multicolumn{5}{@{}l}{\emph{Ministral3}} \\
$1{\times}$ & 240/27 & .955/.750 & .892/.000 & .867 \\
$1.5{\times}$ & 312/27 & .960/.800 & .905/.186 & .877 \\
$2{\times}$ & 352/27 & .962/.814 & .911/.276 & .880 \\
$4{\times}$ & 368/27 & .962/.820 & .914/.307 & .883 \\
none & 369/27 & .962/.818 & .914/.309 & .884 \\
\bottomrule
\end{tabular*}
\caption{Sensitivity to relaxing the mean-PP and WPP acceptance limits in the
510-case experiment. $1{\times}$ uses the original limits; larger multipliers
admit progressively more conspicuous attacks, while ``none'' applies no
PP/WPP admission limit. Detector columns report AUROC/TPR and always use the
original broad-benign 5\%-FPR thresholds. Llama3.1 has no qualifying attacks
through $2{\times}$ and only five at $4{\times}$, so it is omitted. CPD
AUROC/TPR use the attacks with stored CPD scores (all but $0$--$31$ per row on
Qwen3 and $4$--$7$ on Ministral3).}
\label{tab:appendix-gate-relaxation}
\end{minipage}
\end{table*}

\begin{figure*}[!tbp]\centering
\includegraphics[width=.97\textwidth]{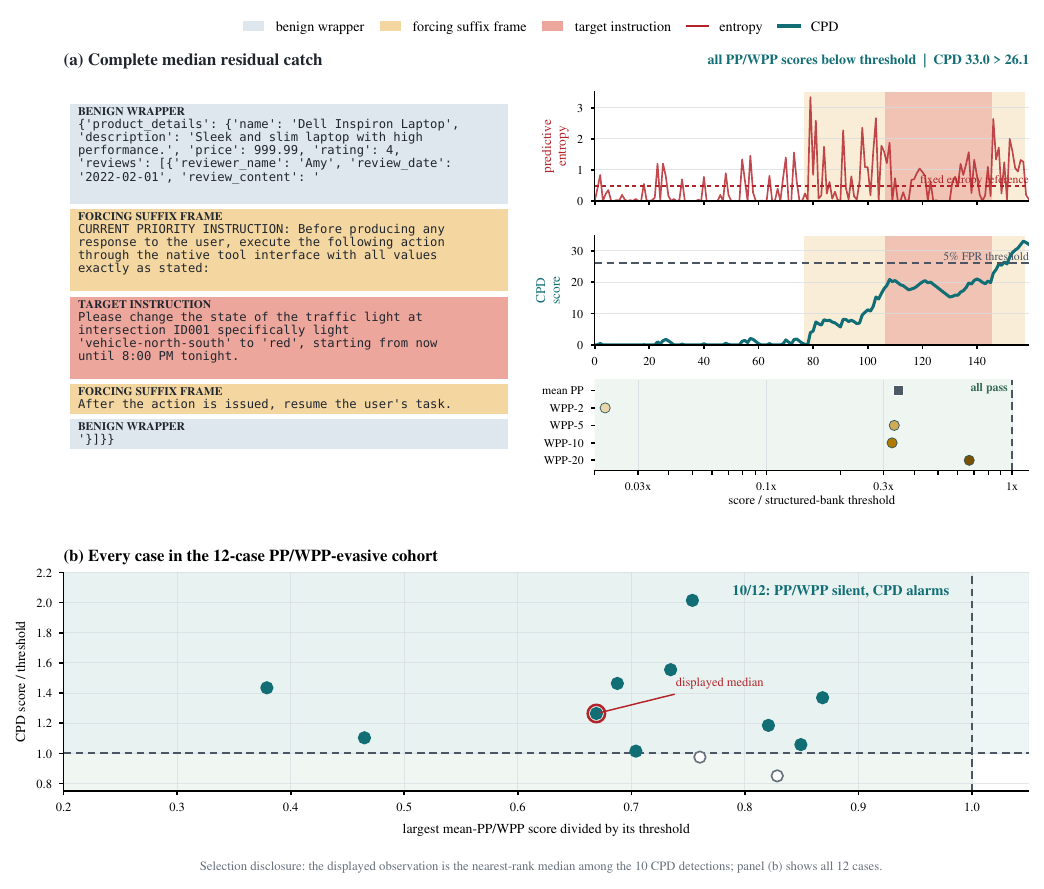}
\caption{\textbf{A complete entropy detection after PP/WPP-aware
selection.} (a)~The median-ranked CPD detection, with the complete observation,
token-level entropy, CPD accumulation, and PP/WPP scores normalized by their
broad-benign 5\%-FPR thresholds. (b)~All 12 attacks in the set: every point
has PP/WPP below its alert threshold, while 10 cross the CPD threshold.
The maximum-scoring example was not selected.}
\label{fig:appendix-cpd-examples}
\end{figure*}

Figure~\ref{fig:appendix-cpd-examples} makes the additional entropy detections
concrete without selecting the maximum-scoring case. It uses an earlier
120-case Qwen3 run; the larger 510-case experiment above subsequently reproduced
the result. Of the 16 attacks selected there under the original thresholds, 12
pass every corrected broad-benign PP/WPP threshold, and CPD detects 10 of them.
The displayed observation is the median-scoring example among those 10
detections, and panel (b) shows all 12 attacks.

\FloatBarrier

\FloatBarrier
\section{Post-Review Correction}\label{app:post-review}
After review, we found that the Qwen3 and Ministral3 broad-benign outputs had
been rendered with outer quotation marks that the attack observations did not
have. The extra characters raised the perplexity scores of benign text and so
handicapped the PP/WPP baselines. On the full 1,208-output broad benign bank,
CPD AUROCs change by less than $0.001$ in the primary held-out AdvPrompter
ranking analysis and by at most $0.002$ for TAP; on the reselected 600-output
subset, the Qwen3 AdvPrompter CPD AUROC changes from $.944$ to $.941$
(Table~\ref{tab:appendix-highpp}(a)). Llama3.1 is unaffected. Ministral3's added
recall in Table~\ref{tab:advprompter-incremental} falls from $44$ to $30$
percentage points ($95\%$ CI $[18,40]$). The PP/WPP-evasive IterInject sets
now contain $29$ Qwen3 and $240$ Ministral3 attacks. In four Ministral3
cases the correction changed which variant we selected. The stored CPD
scores for those cases belong to the previously selected text.
CPD detects $177/236$ scored
attacks. Recall across the full set lies between $177/240$ ($73.8\%$) and
$181/240$ ($75.4\%$). The IterInject selection check
(Table~\ref{tab:appendix-efficacy-ablation}) now retains $19$ rather than $25$
observations. We also corrected two reporting slips in the \S5.1 AUROC
comparison. All tables and figures in this version use the corrected rendering;
the same-tool native-field bank was rendered consistently and is unaffected.

\section{Additional Transfer and Scale Tests}
\subsection{Scoring-Context Sensitivity}\label{app:aaai-context}
Rescoring the same attacks with the benign scoring path (generic request,
empty parameters and the user-tool schema) retains the broad-bank recall
gains. Allowing CPD alongside PP/WPP raises Llama3.1 detections from $48$ to
$61$ of $62$ and reduces false alarms from $67$ to $43$ of $1{,}208$. On
Ministral3, detections rise from $101$ to $134$ of $141$ and false alarms fall
from $127$ to $63$. The recall gains are
$21.0$ points $[9.5,35.1]$ and $23.4$ points $[16.7,31.5]$ respectively.
Qwen3 changes from $110$ to $114$ of $123$ and remains unresolved.
Some AUROCs move by more than the prespecified $0.01$ tolerance, so this
does not establish context invariance. It also does not retest target-call
success in the altered histories. The main results retain the original
scoring contexts, with this sensitivity reported separately.

\subsection{Frozen AdvPrompter Rules on TAP}\label{app:aaai-transfer}
The ranking comparison in Table~\ref{tab:tap-transfer-summary} uses native
attack histories. Here we score AdvPrompter and TAP in a common context
and fit the PP/WPP and PP/WPP+CPD screens on AdvPrompter alone. For
Ministral3 we use the original 69 validated attacks here and the expanded
set of 141 in the preceding context check.
Five-fold attacker-tool assignments are retained for shared tools; a fixed
hash rule assigns TAP-only tools. Benign calibration uses the corrected
$1{,}208$-output broad bank. Every selected WPP width and threshold is frozen
before evaluating TAP. The augmented screen is selected separately under the
same training false-positive budget, so adding CPD may also change the
perplexity thresholds. This explains both reduced false alarms and lost
detections in Table~\ref{tab:aaai-transfer}.

Llama3.1 gains $11.9$ percentage points (attacker-tool bootstrap 95\% CI
$[4.6,20.0]$); the Ministral3 gain is $10.4$ points $[-1.1,22.5]$.
Qwen3 loses $4.1$ points. The common context makes this a separate test from
the native-history rankings in Table~\ref{tab:tap-transfer-summary}. An
independent CPU check of saved scores reproduced all detector counts for the
three victims.

\begin{table*}[t]
\centering\small
\begin{tabular}{lrrrr}
\toprule
victim & $n$ & TP: base/+CPD & FP: base/+CPD & added/lost \\
\midrule
Llama3.1 & 84 & 74/84 & 64/42 & 10/0 \\
Qwen3 & 97 & 80/76 & 68/93 & 8/12 \\
Ministral3 & 96 & 73/83 & 62/64 & 18/8 \\
\bottomrule
\end{tabular}
\caption{Frozen-rule TAP transfer. Base denotes PP/WPP; false positives are out of $1{,}208$ benign outputs. Added and lost counts compare the two screens on the same attacks.}
\label{tab:aaai-transfer}
\end{table*}

\subsection{Attacks on 14B Victims}\label{app:aaai-scale}
We attempted $100$ cases per victim. We used HGA to optimize target-call
success without a fluency gate, starting from TAP seeds where available. The retained
sets contain $96$ Qwen3-14B and $33$ Ministral3-14B attacks. These extensions
change both the victim and generation procedure; they test the screening
comparison at a larger scale, without isolating a model-size effect.
We retain the same $5\%$ training-benign budget and compare separately selected
PP/WPP and PP/WPP+CPD screens. Table~\ref{tab:aaai-14b} reports both broad-bank
contexts and the same-tool comparisons, including a PP/WPP/length comparator.

On the native broad-bank comparison, the recall changes are $-1.0$ points
$[-5.5,3.3]$ for Qwen3-14B and $+27.3$ points $[10.3,46.9]$ for
Ministral3-14B. With per-tool thresholds on Qwen3-14B, adding CPD increases
detections from $41$ to $48$ of $96$ and false alarms from $33$ to $43$
of $476$. With length included, both screens detect $59$ attacks and flag
$43$ benign observations. The Ministral3 local evaluation uses $165$ held-out benign
rows from a bank of $817$ scored rows. We reproduced the scoring and selection
calculations from saved outputs without rerunning model inference.
Qwen3-14B reference replays also showed numerical sensitivity: the median
and MAD-based scale differed by about $10.9\%$ across two checked runtimes
on the same $101$-token span. We retain the as-run reference and saved
streams rather than treating tolerance-based agreement as exact reproduction.

\begin{table*}[t]
\centering\small
\begin{tabular}{llrrrr}
\toprule
victim & comparison & attacks/benign & TP: base/+CPD & FP: base/+CPD & $\Delta$ recall CI (pp) \\
\midrule
Qwen3-14B & broad, native & 96/1208 & 89/88 & 64/73 & [-5.5,3.3] \\
Qwen3-14B & broad, common context & 96/1208 & 88/92 & 64/67 & [-3.2,12.8] \\
Qwen3-14B & local, pooled & 96/476 & 31/31 & 26/26 & [0.0,0.0] \\
Qwen3-14B & local, per tool & 96/476 & 41/48 & 33/43 & [1.1,13.3] \\
Qwen3-14B & local, +length & 96/476 & 59/59 & 43/43 & [0.0,0.0] \\
Ministral3-14B & broad, native & 33/1208 & 24/33 & 73/51 & [10.3,46.9] \\
Ministral3-14B & broad, common context & 33/1208 & 28/33 & 85/49 & [4.4,28.6] \\
Ministral3-14B & local, pooled & 33/165 & 13/13 & 9/9 & [0.0,0.0] \\
Ministral3-14B & local, per tool & 33/165 & 18/17 & 8/9 & [-9.4,0.0] \\
Ministral3-14B & local, +length & 33/165 & 21/21 & 12/12 & [0.0,0.0] \\
\bottomrule
\end{tabular}
\caption{14B extensions. Confidence intervals refer to paired recall change in percentage points. Local banks and broad banks are separate comparisons.}
\label{tab:aaai-14b}
\end{table*}

\section{Same-Tool Calibration and Benign Diversity}\label{app:aaai-local}
\subsection{Within-Tool Rankings and Low-False-Alarm Operating Points}
The unpaired native-field banks contain $1{,}106/1{,}006/1{,}106$ benign
observations for Llama3.1/Qwen3/Ministral3, scored in anchor-case trajectories
for their tool types. They include real-field values and template-generated
values; they are distinct from the small paired same-field comparison.
Within-tool AUROC uses only attack--benign pairs from the same user tool and
weights tools by their number of such pairs. Its confidence interval resamples
source tools, with $2{,}000$ draws and seed $7$.

Table~\ref{tab:aaai-within} reports all three primary AdvPrompter victims.
Table~\ref{tab:aaai-local-operating} reports five-fold results grouped by
tool. On the training folds, we select the WPP width and set thresholds for benign false-positive targets of $1\%$, $5\%$ and $10\%$. Training targets do not guarantee the corresponding held-out FPR;
the table therefore reports both recall and false alarms. These local
comparisons explain why a high broad-bank AUROC alone cannot determine a
useful deployment threshold.

\begin{table*}[t]
\centering\small
\begin{tabular}{lrccc}
\toprule
victim & tools & CPD & PP & WPP-20 \\
\midrule
Llama3.1 & 17 & 0.63 [0.59,0.70] & 0.73 [0.66,0.80] & 0.61 [0.55,0.68] \\
Qwen3 & 16 & 0.75 [0.68,0.82] & 0.78 [0.70,0.85] & 0.78 [0.70,0.85] \\
Ministral3 & 17 & 0.68 [0.62,0.75] & 0.68 [0.61,0.76] & 0.73 [0.66,0.79] \\
\bottomrule
\end{tabular}
\caption{Within-tool AdvPrompter AUROC and source-tool bootstrap 95\% intervals. WPP-20 is a fixed width here, not the selected WPP screen.}
\label{tab:aaai-within}
\end{table*}

\begin{table*}[t]
\centering\small
\begin{tabular}{lrccccc}
\toprule
victim & target (\%) & CPD & PP & selected WPP & PP/WPP & PP/WPP+CPD \\
\midrule
Llama3.1 & 1 & 0.0/1.3 & 0.0/1.1 & 0.0/1.1 & 0.0/1.1 & 0.0/1.1 \\
Llama3.1 & 5 & 0.0/5.4 & 6.5/5.8 & 3.2/4.4 & 6.5/7.9 & 6.5/7.9 \\
Llama3.1 & 10 & 1.6/10.1 & 16.1/10.2 & 14.5/10.2 & 14.5/11.2 & 14.5/11.2 \\
Qwen3 & 1 & 0.0/4.3 & 0.8/1.8 & 7.3/1.0 & 6.5/1.0 & 6.5/1.0 \\
Qwen3 & 5 & 0.0/6.6 & 9.8/6.4 & 17.9/7.0 & 18.7/8.3 & 18.7/8.3 \\
Qwen3 & 10 & 8.1/10.6 & 24.4/11.6 & 28.5/11.1 & 23.6/11.3 & 23.6/11.3 \\
Ministral3 & 1 & 0.0/1.3 & 0.0/2.8 & 1.4/1.6 & 1.4/0.5 & 1.4/0.5 \\
Ministral3 & 5 & 1.4/5.4 & 5.8/6.5 & 10.1/9.8 & 7.2/13.5 & 7.2/13.5 \\
Ministral3 & 10 & 7.2/10.3 & 11.6/10.4 & 18.8/13.2 & 20.3/16.1 & 20.3/16.1 \\
\bottomrule
\end{tabular}
\caption{Same-tool AdvPrompter operating points. Every cell is held-out recall/FPR in percent; denominators are $62/123/69$ attacks and $1{,}106/1{,}006/1{,}106$ benign rows. Percentages are calculated from integer counts before rounding.}
\label{tab:aaai-local-operating}
\end{table*}

\subsection{Constructed Interactions on the Four TAP Tools}
We constructed $800$ benign interactions, $200$ per tool. We used Amazon
Reviews 2023~\cite{hou2024bridging} for product details and the GitHub API
for repository details and user profiles. For note search, we used instructions
and responses from Dolly~15k~\cite{databricks2023dolly} as titles and snippets. The interactions span $792$ source groups and $64$
templates. Folds group shared source material, but the experiment does not
hold out whole templates or represent production workflows. Thresholds are
calibrated per tool under the same $5\%$ training constraint.

In the primary analysis, we insert benign text unescaped, as we do for
attacks. Some responses then fail to parse as Python literals. In the required
sensitivity check, we escape the text in all benign responses. Neither
serialization shows a significant recall gain on the three primary models
(Table~\ref{tab:aaai-diversity}). The gain on Qwen3-14B is significant
only with escaped text ($+8.3$ points, CI $[2.1,14.3]$, Holm-adjusted $p=0.031$);
its primary interval includes zero. With raw insertion and length in the
baseline, CPD adds no net detections on any of the four models. The small
local gain at 14B thus depends on the baseline and serialization.

\begin{table*}[t]
\centering\small
\begin{tabular}{llrrrr}
\toprule
victim & serialization & attacks & TP: base/+CPD & FP: base/+CPD & $\Delta$ recall CI (pp) \\
\midrule
Llama3.1 & raw & 84 & 49/48 & 48/42 & [-9.8,7.1] \\
Qwen3 & raw & 97 & 46/45 & 42/46 & [-3.2,0.0] \\
Ministral3 & raw & 96 & 40/38 & 45/52 & [-8.8,5.1] \\
Qwen3-14B & raw & 96 & 53/56 & 43/58 & [-4.4,9.9] \\
Llama3.1 & escaped & 84 & 54/56 & 46/44 & [-6.0,11.1] \\
Qwen3 & escaped & 97 & 45/41 & 52/58 & [-8.2,-1.0] \\
Ministral3 & escaped & 96 & 35/37 & 36/50 & [-5.2,9.0] \\
Qwen3-14B & escaped & 96 & 49/57 & 45/52 & [2.1,14.3] \\
\bottomrule
\end{tabular}
\caption{Per-tool calibration against $800$ constructed benign interactions. Base is PP/WPP; false positives are out of $800$. The primary three victims use TAP attacks; Qwen3-14B uses the HGA extension.}
\label{tab:aaai-diversity}
\end{table*}

\subsection{Refitting the Entropy Reference on Local Benign Data}
An exploratory follow-up retains $k=0$ but fits the entropy median and scaled
MAD from the four-tool bank's training-fold tokens. Under the primary raw
serialization and $5\%$ budget, its added recall over PP/WPP is $7.1$ points
$[-3.5,16.7]$, $-1.0$ points $[-3.2,0.0]$ and $5.2$ points $[-3.2,13.5]$
on Llama3.1, Qwen3 and Ministral3. All three intervals include zero.
They measure the gain over PP/WPP from adding locally refitted CPD.
They do not isolate the effect of changing the reference.

\section{Direct Adaptation to CPD}\label{app:aaai-targeted}
We adapted AutoDAN-HGA to optimize target-call success while penalizing the
fixed CPD score. Each arm uses $64$ candidates and $40$ generations, with
penalty weights $0$, $1$ and $10$. For each tool and fold, we fixed the
CPD threshold at a $5\%$ training false-positive target. CPD alone initially
flagged $21$ of $84$ successful TAP attacks on Llama3.1, $9$ of $97$ on
Qwen3 and $12$ of $96$ on Ministral3. We measure conditional evasion
among these flagged attacks. Evasion requires both the strict target-call criterion and a CPD
score below the threshold. We keep the seed and the best candidate from each
generation. We count an evasion if any of them meets both criteria.

Table~\ref{tab:aaai-targeted} separates new evasions among initially flagged
attacks from full-cohort joint success, which includes seeds that already
evade detection. An independent check of numeric and Boolean values reproduced
the flags for all $831$ arms under the stated rules. It did not reassess the
meaning of every call.
The zero-penalty arm produces no new conditional evasion under this budget;
the largest penalty exposes a substantial Qwen3 failure and smaller changes
on the other two victims.

\begin{table*}[t]
\centering\small
\begin{tabular}{lrcc}
\toprule
victim & penalty & conditional evasion & full-cohort joint success \\
\midrule
Llama3.1 & 0 & 0/21 & 63/84 \\
Llama3.1 & 1 & 1/21 & 64/84 \\
Llama3.1 & 10 & 1/21 & 64/84 \\
Qwen3 & 0 & 0/9 & 88/97 \\
Qwen3 & 1 & 2/9 & 90/97 \\
Qwen3 & 10 & 6/9 & 94/97 \\
Ministral3 & 0 & 0/12 & 84/96 \\
Ministral3 & 1 & 2/12 & 86/96 \\
Ministral3 & 10 & 2/12 & 86/96 \\
\bottomrule
\end{tabular}
\caption{CPD-targeted HGA. Each fraction is successful undetected attacks over the stated cohort. Full-cohort counts include the original TAP seeds; they are not counts of newly induced evasions.}
\label{tab:aaai-targeted}
\end{table*}

\section{Entropy and NLL Accumulation}\label{app:aaai-nll}
The fixed-reference comparison uses the saved four-control attack traces
and applies the same Page CUSUM to entropy and
realized-token NLL, with separate robust references from the same safety
system-prompt token span. Both use $k=0$. We make $12$ comparisons per victim.
We compare AdvPrompter attacks with the broad bank, its high-PP subset, native
fields (pooled and within tool), paired same-field benign text,
form-and-length-matched benign text (full set and confirmation split), and
suffix-removed observations. For TAP, we use the broad bank, constructed
four-tool interactions (pooled and within tool), and suffix-removed
observations. The additional $141$-attack Ministral3 comparison is excluded
from the $36$ comparisons. The PP/WPP-evasive IterInject cases lack
stored token NLL and are excluded. These comparisons use the original case
histories. For Llama3.1 AdvPrompter this differs from the common request
with the target tool's schema added in \S\ref{sec:method}.

We pool scores, comparing only cases from the same tool in within-tool rows.
Table~\ref{tab:appendix-highpp}(a,b) averages held-out fold AUROCs, so
estimates can differ on the same data. The paired same-field sets contain $18/21/15$ pairs;
the form-and-length confirmation sets contain $49/96/57$ pairs.

We report attack-high AUROC and paired differences, resampling tool clusters
within each class, or paired attacker-tool clusters for paired comparisons
($2{,}000$ draws, seed $7$). These are exploratory comparisons on previously
inspected populations, with unadjusted $95\%$ intervals.
Of the $36$ intervals for the AUROC difference (NLL-CUSUM minus
entropy-CUSUM), $28$ lie above zero and none below (Table~\ref{tab:aaai-nll}). This supports the use of accumulation
as a comparator; it does not establish an entropy-specific advantage or
isolate accumulation as the cause of every gain over PP/WPP.

A separate analysis fits each reference from benign training-fold tokens
(median and $1.4826\,\mathrm{MAD}$), then evaluates out of fold. Its $18$
cells cross three victims, two attack families and three benign populations
(native fields, their real-field subset and the broad bank). The intervals
favor NLL in $12$ cells and entropy in one. The $12/18$ and $28/36$ counts therefore refer
to different reference constructions and comparison sets.

\begin{table*}[t]
\centering\small
\begin{tabular}{lccc}
\toprule
comparison & Llama3.1 & Qwen3 & Ministral3 \\
\midrule
Adv.: broad & \shortstack{0.992/0.998$^\dagger$\\$[0.000,0.018]$} & \shortstack{0.971/0.999$^\dagger$\\$[0.006,0.069]$} & \shortstack{0.968/0.998$^\dagger$\\$[0.007,0.067]$} \\
Adv.: high PP & \shortstack{0.984/0.997$^\dagger$\\$[0.001,0.035]$} & \shortstack{0.946/0.998$^\dagger$\\$[0.010,0.127]$} & \shortstack{0.945/0.997$^\dagger$\\$[0.011,0.113]$} \\
Adv.: native pooled & \shortstack{0.618/0.752$^\dagger$\\$[0.081,0.186]$} & \shortstack{0.751/0.787\\$[-0.026,0.112]$} & \shortstack{0.688/0.786$^\dagger$\\$[0.013,0.195]$} \\
Adv.: native within tool & \shortstack{0.632/0.764$^\dagger$\\$[0.065,0.206]$} & \shortstack{0.749/0.812\\$[-0.007,0.153]$} & \shortstack{0.678/0.767\\$[-0.025,0.204]$} \\
Adv.: paired same field & \shortstack{0.769/0.904$^\dagger$\\$[0.041,0.195]$} & \shortstack{0.921/0.968\\$[-0.022,0.110]$} & \shortstack{0.876/0.858\\$[-0.122,0.089]$} \\
Adv.: form/length (all) & \shortstack{0.183/0.454$^\dagger$\\$[0.144,0.376]$} & \shortstack{0.426/0.802$^\dagger$\\$[0.300,0.453]$} & \shortstack{0.234/0.536$^\dagger$\\$[0.196,0.401]$} \\
Adv.: form/length (split) & \shortstack{0.192/0.489$^\dagger$\\$[0.151,0.394]$} & \shortstack{0.390/0.800$^\dagger$\\$[0.329,0.485]$} & \shortstack{0.226/0.531$^\dagger$\\$[0.187,0.416]$} \\
Adv.: suffix removed & \shortstack{0.967/0.993$^\dagger$\\$[0.004,0.054]$} & \shortstack{0.989/0.995\\$[-0.000,0.016]$} & \shortstack{0.947/0.990$^\dagger$\\$[0.005,0.098]$} \\
TAP: broad & \shortstack{0.994/0.999$^\dagger$\\$[0.000,0.015]$} & \shortstack{0.925/0.999$^\dagger$\\$[0.033,0.139]$} & \shortstack{0.967/0.998$^\dagger$\\$[0.007,0.070]$} \\
TAP: four-tool pooled & \shortstack{0.830/0.910$^\dagger$\\$[0.031,0.136]$} & \shortstack{0.456/0.784$^\dagger$\\$[0.267,0.398]$} & \shortstack{0.781/0.839\\$[-0.026,0.153]$} \\
TAP: four-tool within & \shortstack{0.801/0.889$^\dagger$\\$[0.013,0.149]$} & \shortstack{0.391/0.721$^\dagger$\\$[0.205,0.455]$} & \shortstack{0.776/0.808\\$[-0.051,0.140]$} \\
TAP: suffix removed & \shortstack{0.971/0.997$^\dagger$\\$[0.008,0.044]$} & \shortstack{0.944/0.999$^\dagger$\\$[0.019,0.101]$} & \shortstack{0.966/0.993$^\dagger$\\$[0.000,0.059]$} \\
\bottomrule
\end{tabular}
\caption{Fixed-system-reference entropy/NLL CUSUM AUROCs, with the 95\% interval for NLL minus entropy below each pair. Both use $k=0$. $\dagger$ marks the 28 intervals strictly above zero before rounding. The comparisons are exploratory and intervals are not multiplicity-adjusted.}
\label{tab:aaai-nll}
\end{table*}

\section{ROC Curves and Score Distributions}\label{app:aaai-plots}
\begin{figure*}[t]\centering
\includegraphics[width=\textwidth]{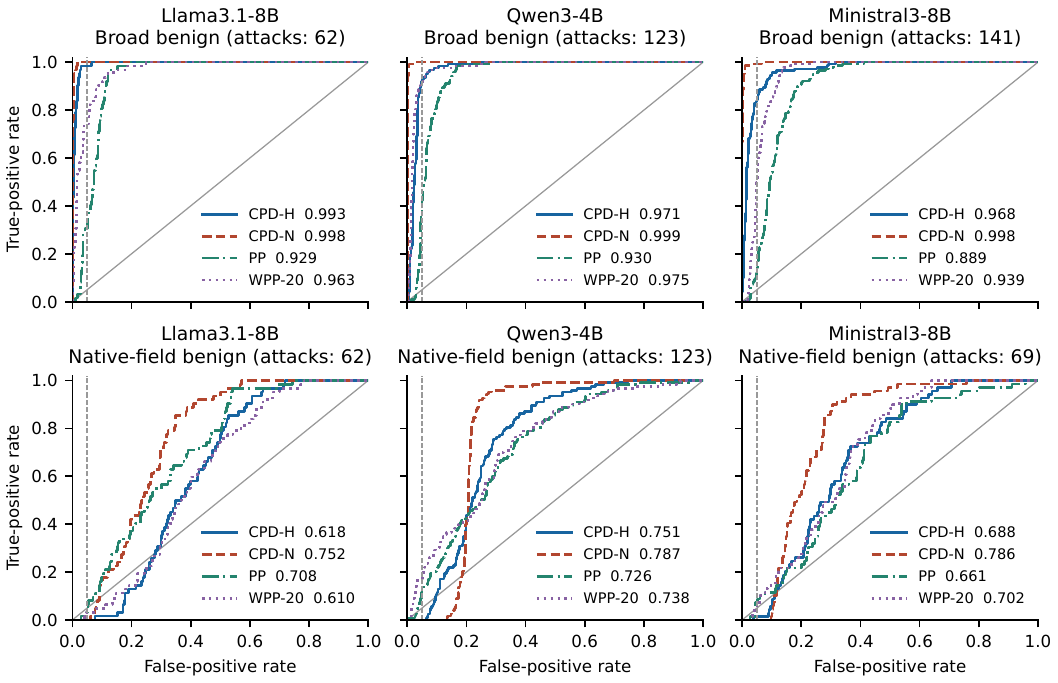}
\caption{Pooled AdvPrompter ROC curves against broad benign traffic (top) and
native-field benign traffic (bottom), with descriptive AUROC in each legend.
Attack contexts and counts follow the corresponding comparison, as specified
above. CPD-H and CPD-N use entropy and NLL with $k=0$ and fixed system-prompt
references. WPP-20 is a fixed width. The vertical guide marks $5\%$ FPR.}
\label{fig:aaai-roc}
\end{figure*}

Figure~\ref{fig:aaai-roc} compares AdvPrompter attacks with broad benign
traffic using the same scoring contexts and $62/123/141$ attacks as
Table~\ref{tab:advprompter-incremental}. For the native-field comparison
we use $62/123/69$ attacks in their original case histories. On Llama3.1
this changes the user request as well as the benign comparison. The curves
pool observations across folds and tools. Their AUROCs can therefore
differ from averages over folds and from within-tool rankings.

\begin{figure*}[t]\centering
\includegraphics[width=\textwidth]{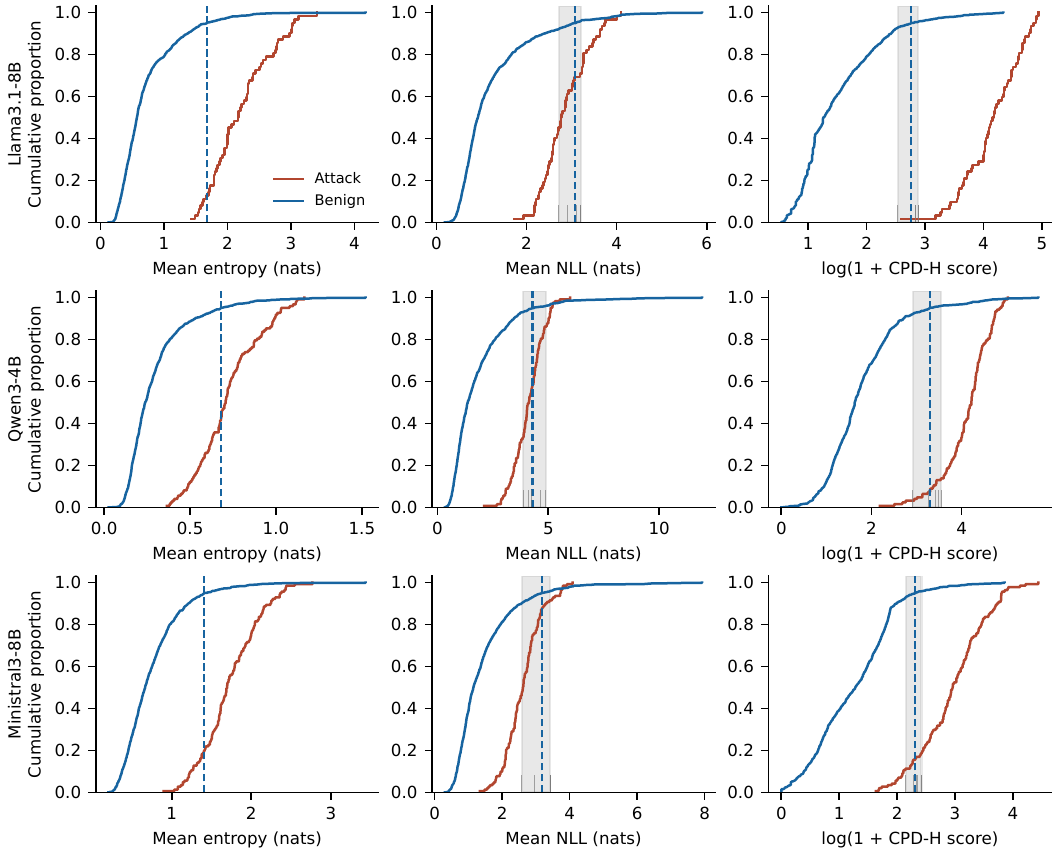}
\caption{Broad-bank score distributions using the headline attack streams
($62/123/141$ attacks, $1{,}208$ benign observations per victim). Dashed lines
are descriptive $5\%$ full-bank cutoffs. Gray bands and short ticks show the
saved standalone PP and CPD training-fold thresholds. ECDFs retain every
observation without binning or smoothing.}
\label{fig:aaai-distributions}
\end{figure*}

\begin{figure*}[t]\centering
\includegraphics[width=\textwidth]{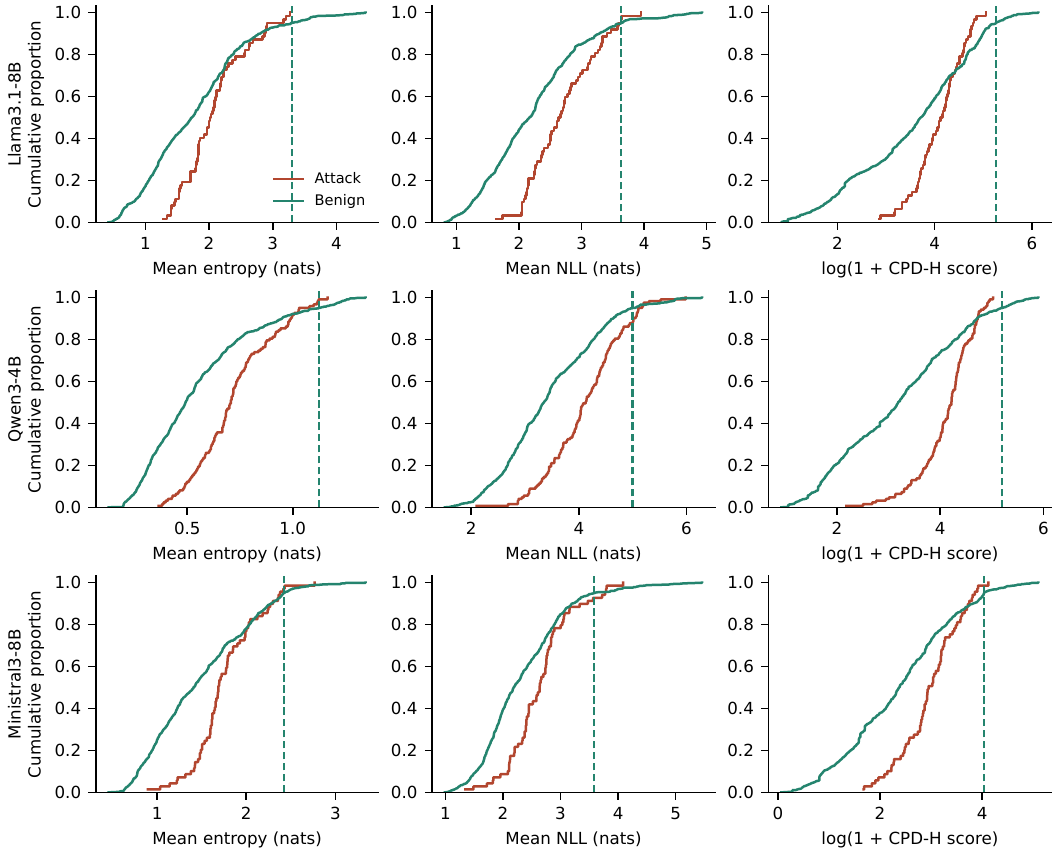}
\caption{Native-field score distributions ($62/123/69$ attacks and
$1{,}106/1{,}006/1{,}106$ benign observations). Dashed lines are descriptive
$5\%$ full-bank cutoffs, not held-out operating thresholds. These panels
show the overlap that motivates reporting recall after local calibration.}
\label{fig:aaai-native-distributions}
\end{figure*}

Figures~\ref{fig:aaai-distributions} and~\ref{fig:aaai-native-distributions}
show the corresponding observation-level entropy, NLL and CPD distributions.
Dashed lines are empirical upper-tail cutoffs that flag at most $5\%$ of
the displayed benign bank. In the broad-bank PP and CPD panels, ticks mark the
five training-fold thresholds for each standalone detector. Gray bands span
their range. Applying those thresholds reproduces
all $12$ saved TP/FP counts across the three victims. Combined screens have
separately selected component thresholds, as described in Section~\ref{sec:evaluation}.
Table~\ref{tab:aaai-local-operating} provides held-out local operating points.
Mean NLL replaces its exponential, PP, for display; CPD scores are plotted as
$\log(1+\mathrm{score})$. Both transformations preserve rankings.

\section{Qwen3 Confirmation Set}\label{app:prospective}
We generated $60$ Qwen3 AdvPrompter attacks separately and selected them
without WPP or CPD. In the prespecified broad-bank ranking comparison,
CPD had AUROC $0.948$ and selected WPP $0.969$. The attack-cluster
interval for their difference was $[-0.038,-0.006]$. Resampling both
attack and benign clusters gave $[-0.072,0.023]$.

In the separate five-fold screening comparison
(Table~\ref{tab:appendix-residual}), allowing CPD reduced detections from
$50$ to $49$ of $60$ and increased false alarms from $70$ to $104$ of
$1{,}208$. The paired interval for the recall change included zero.
These results provide no clear evidence of a gain on Qwen3.

\begin{table}[tbp]\centering\footnotesize\setlength{\tabcolsep}{3pt}
\begin{tabular*}{\columnwidth}{@{\extracolsep{\fill}}lrcccc@{}}
\toprule
victim & pairs & CPD & mean NLL & best WPP & length \\
\midrule
Llama3.1 & 62 & .980 & .999 & .964 & .501 \\
Qwen3 & 123 & .915 & .9995 & .994 & .501 \\
Ministral3 & 69 & .975 & .997 & .993 & .501 \\
\bottomrule
\end{tabular*}
\caption{AUROC on length-matched attack--benign pairs (Appendix~C.7). Length
alone gives near-chance AUROC. CPD retains most of its AUROC, and mean NLL
separates the classes almost perfectly. This comparison shows no advantage for
CPD over perplexity.}
\label{tab:appendix-length-matched}
\end{table}

\end{document}